\documentclass{aa}  

\newcommand{\Ha}{H$\alpha$}

\usepackage{graphicx}
\usepackage{txfonts}
\usepackage{subcaption}
\usepackage{lscape}
\usepackage{placeins}

\makeatletter
\newcommand{\settabletype}{\def\@captype{table}}
\makeatother

\begin{document}

   \title{The inner gas-disc dispersal timescale in Orion}

\author{G.~Beccari\inst{1}\thanks{Corresponding author: \email{gbeccari@eso.org}}
   \and H.\,M.\,J.~Boffin\inst{1}
   \and C.\,F.~Manara\inst{1}
   \and L.~Piscarreta\inst{1}
   \and T.~Jerabkova\inst{2}}

\institute{European Southern Observatory, Karl-Schwarzschild-Strasse 2,
           85748 Garching bei M\"unchen, Germany
      \and Department of Theoretical Physics and Astrophysics, Faculty of
           Science, Masaryk University, Kotl\'a\v{r}sk\'a 2, Brno 611 37,
           Czech Republic}

   \date{Received 14 September 2026 / Accepted 11 December 2026}

\abstract
{The rate at which pre-main-sequence (PMS) stars stop accreting gas from their protoplanetary discs sets the timescale available for giant-planet formation. Most of the studies published so far of this timescale rely on heterogeneous compilations of clusters observed with different instruments, disc diagnostics, and age scales, and have recently been questioned as being biased by distance-dependent selection effects. We measured the gas-disc dispersal timescale homogeneously across a single star-forming complex, Orion~A and B, using the H$\alpha$ photometry from VST/OmegaCAM as accretion diagnostic, while membership was assigned by applying the \texttt{OPTICS} clustering algorithm to the \textit{Gaia} DR3 astrometric parameters. We isolated 25 kinematically coherent sub-populations, hosting more than 6000 members, and we identified 692 bona fide accretors from their H$\alpha$ excess.
The decline of the accretor fraction with the sub-population age is consistent with an exponential decline with
$\tau_{\rm acc}=2.10^{+0.13}_{-0.14}$~Myr, in full agreement with the
previous spectroscopic benchmark, here established homogeneously
within a single complex and on one age scale. The timescale is a factor of
$\sim2$ shorter than the one measured for the inner dust disc, as expected if
accretion ceases before the dust is cleared, and it cannot be ascribed to a
distance-dependent selection bias affecting heterogeneous compilations. Towards
the centre of the Orion Nebula Cluster, where we complemented our data with HST/WFPC2 photometry,
the radial decline of the accretor fraction is fully accounted for by the local
median age of the population, leaving no residual signature of the environment
on the survival of the inner discs.}


   \maketitle
   \nolinenumbers

\section{Introduction}
\label{sec:intro}

The lifetime of the gas-rich protoplanetary disc sets an important limit on the timescale available for giant planets to form. Once a pre-main-sequence (PMS) star stops accreting gas from its inner disc, the raw material for assembly of gaseous planets is effectively removed, even if dust grains and planetesimals persist for longer. Measuring the gas-disc dispersal timescale is therefore a fundamental constraint on planet-formation theories. The most direct observational tracer of ongoing gas accretion is the H$\alpha$ emission produced by magnetospheric accretion columns~\citep{muzerolle98,hartmann98,hartm16}, and homogeneous studies of the accretor fraction $f_{\rm acc}$ in young clusters have consistently pointed to a characteristic e-folding timescale of $\tau_{\rm acc}$ of 2--3~Myr \citep[e.g.][]{mamajek09,fedele10,delf25}.

This gas-accretion clock is, however, physically distinct from the dust-disc clock traced by near- to mid-infrared excess. The latter probes the survival of small dust grains in the inner disc, which dissipate with characteristic timescales of $\tau_{\rm dust}$ of 5--6~Myr \citep{haisch01,hernandez07,fedele10,pfalzner22}. The offset between the two clocks is expected as gas accretion must cease before the inner dust disc is fully cleared, but the magnitude of the offset remains open. In particular, \citet{pfalzner22} reported that heterogeneous compilations of clusters observed at different distances, with different mass completeness limits and mixed disc diagnostics, may introduce a distance-dependent bias that artificially steepens the decline of the accretor fraction~\citep{ribas15}. Moreover, the uncertainties in the physics of the stellar models have a significant impact on the estimation of the disc lifetime~\citep{bell13,pol26}.

The Orion~A and B molecular clouds provide an ideal laboratory to investigate $\tau_{\rm acc}$ within one star-forming complex. Located at a median distance of $\approx390$~pc, the complex hosts the Orion Nebula Cluster (ONC) together with a rich network of lower-density sub-associations spanning ages from $\lesssim2$~Myr to $\sim10$~Myr~\citep{blaauw64,genzel89,brown94,bally08,cabsolano08,koun18,gro21}. The ONC itself is of special interest because the massive OB stars at the centre of the Trapezium~\citep{robberto13} are a strong source of far-ultraviolet radiation \citep{odell93,trap98,stoe99,odell01,ros26} that could, in principle, photoevaporate protoplanetary discs in the core and modify $f_{\rm acc}$ beyond the effect of pure age evolution \citep[e.g.][]{belly00,rosotti17,aru24}. Whether such environmental modulation is detectable in the accretor fraction remains an open question~\citep{ans17,mauco23}.

In this paper we use narrow-band H$\alpha$ and broad-band $r,i$ photometry from the Accretion Discs in H$\alpha$ with OmegaCAM (ADHOC) survey \citep{adhoc}, and astrometry from \textit{Gaia}~DR3 \citep{gaia16,gaiadr3} to investigate the fraction of accretors in Orion A and B.

\section{Observations}
\label{sec:obs}

The primary catalogue used in this paper was obtained within the
ADHOC survey.
In particular, the images were collected with the wide-field
(1\,deg$^2$ field of view) optical camera OmegaCAM on the 2.6-m VLT
Survey Telescope (VST) at Cerro Paranal in Chile. The images were taken
following the same observing strategy adopted by the VST Photometric
\Ha\ Survey of the Southern Galactic Plane and Bulge (VPHAS+;
\citealt{vphas}), and the data were processed (from reduced data
to stellar photometry) through the pipeline specifically designed to
deal with OmegaCAM data at the Cambridge Astronomical Survey Unit
(CASU). The data covering Orion A were acquired with ESO Programme
096.C-0730(A) and were already presented by
\citet{becc17}. The data covering the Orion B region were instead
collected through ESO Programme 098.C-0850(A).

A detailed description of the throughput of the OmegaCAM filters adopted
in this work, including the \Ha\ one, was given by \citet{vphas}.
While we will elaborate later on the specific method, we stress here
that the use of the \Ha\ filter, kindly provided by the VPHAS+
consortium, is essential, as it makes it possible to identify bona fide PMS stars
undergoing mass accretion from a protoplanetary disc down to the
low-mass regime, something that the \textit{Gaia} data alone cannot yet provide.
The photometric calibration of the final catalogue covering both Orion A
and B was checked against a catalogue of stars from the American
Association of Variable Star Observers (AAVSO) Photometric All-Sky Survey
(APASS; \citealt{henden16}), in the AB photometric system, used as a
secondary standard catalogue. The final OmegaCAM catalogue samples
homogeneously the stellar populations in a region of
$\approx 12.53 \times 14.5$\,deg (i.e. $\approx 89 \times 104.5$\,pc at
a distance of 400\,pc), centred on the ONC and down to $r \sim 20$\,mag.

\begin{figure}
\centering
\includegraphics[width=\hsize]{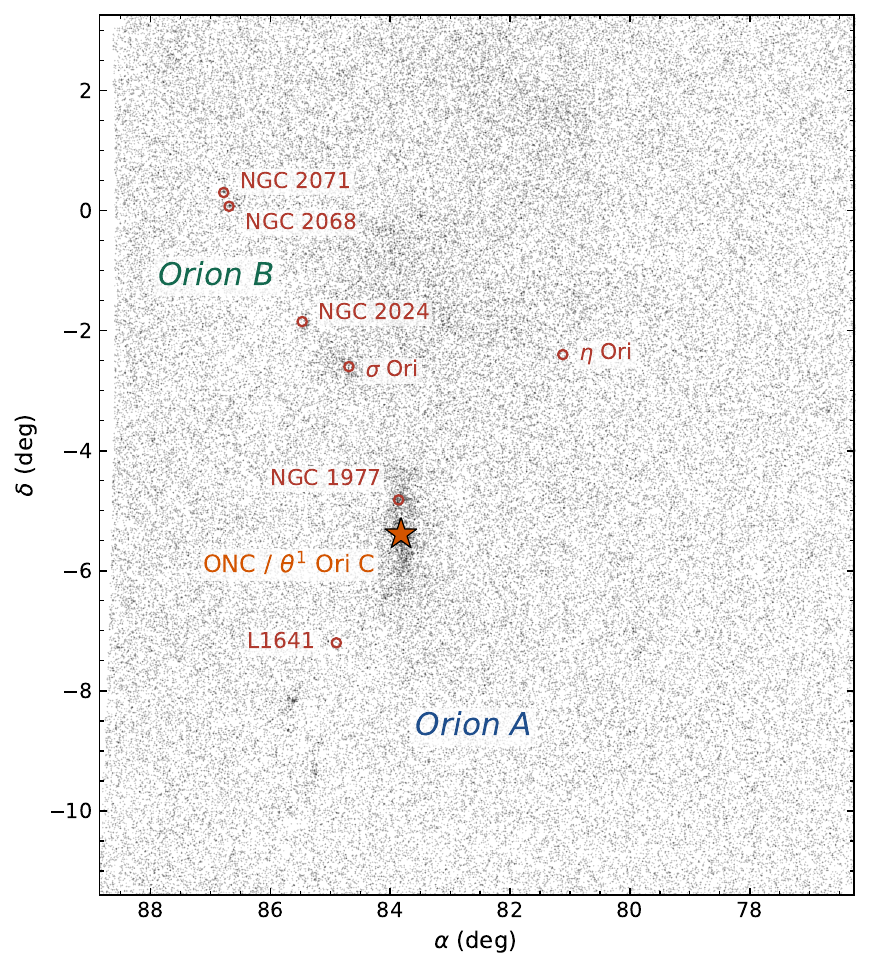} 
\caption{Sky coverage of the OmegaCAM data used in this paper. The sources
in common between the OmegaCAM and \textit{Gaia} catalogues are shown as grey points.
Open circles and labels mark well-known regions of the complex, given to locate
the Orion~A and Orion~B star-forming regions on the sky, while the star marks
the position of $\theta^1$~Ori~C within the ONC.}
\label{fig:sky}
\end{figure}

The final catalogue includes, for each object, broad-band $r$- and
$i$-band photometry, together with narrow-band \Ha\ magnitudes. We show
in Fig.~\ref{fig:sky} the distribution on the sky of the OmegaCAM data
(grey points). A few structures are recognisable in the map: white
regions are typically affected by strong extinction from the molecular
cloud, while darker regions are associated with high stellar density.
The most prominent structure is the clustering of stars around the ONC
at $\alpha = 83.82$\,deg, $\delta = -5.39$\,deg (i.e. around the location of
$\theta^1$\,Ori\,C).

With the aim of providing accurate astrometric properties to the stars
sampled in the OmegaCAM catalogue, we retrieved a catalogue of sources from
the \textit{Gaia} archive\footnote{\url{https://gea.esac.esa.int/archive/}}. The
catalogue is centred on the ONC and extends out to a radius of 12
deg, thus fully covering the region sampled with OmegaCAM. We only
retrieved objects with parallax $\varpi > 2$\,mas, leaving at this stage
the \texttt{parallax\_over\_error} parameter ($\varpi/\sigma_\varpi$, the
\textit{Gaia} DR3 parallax significance) unconstrained. The
catalogue includes a total of 399\,760 objects. The cut at
$\varpi > 2$\,mas safely includes the population of Orion
while reducing the amount of spurious objects \citep{tere19}.
The radial extent of the catalogue encompasses both the Orion A and B
regions and the whole OmegaCAM photometric catalogue.

We used the \texttt{C3} tool from \citet{c3} to identify the stars in
common between the OmegaCAM and the \textit{Gaia} catalogues. \texttt{C3} is a command-line
open-source Python script that, among several other options, can
cross-match two catalogues based on the $\alpha$ and $\delta$
coordinates of the sources. We used the \texttt{sky} matching algorithm
with the \texttt{best} matching option and a fixed sky partition using a
circular selection region with a radius of 50\,arcsec.

We found 132\,120 stars in common between the OmegaCAM and the \textit{Gaia} data.
Among the stars in \textit{Gaia} falling within the field of view covered by the
OmegaCAM catalogue and not having a counterpart in it, the vast majority
(94\%) have $\texttt{parallax\_over\_error} < 5$. At the distance of
Orion ($\varpi\approx2.5$\,mas) that threshold corresponds to
$\sigma_\varpi>0.5$\,mas (i.e. a distance uncertainty larger than 20\%): a star
at 400\,pc then has a $1\sigma$ range of 333--500\,pc, the asymmetry following
from $d=1000/\varpi$. Such large distance uncertainties motivate the parallax filtering applied in the sample. Moreover, as discussed
by \citet{tere19}, the OmegaCAM data suffer from
incompleteness within an area of 5\,arcmin radius around the Trapezium.
The incompleteness is due to the saturation of the OmegaCAM detector caused by the
strong emission from the ionised dense molecular cloud illuminated by
the massive OB stars at the centre of the ONC.

\section{Clustering with \texttt{OPTICS}}
\label{sec:optics}

We used the \texttt{OPTICS} algorithm (Ordering Points To Identify the Clustering
Structure; \citealt{optics}) to identify spatial and kinematic
substructures in our final catalogue combining OmegaCAM photometry and \textit{Gaia}
DR3 astrometry. \texttt{OPTICS} is a density-based method that generalises the
commonly adopted \texttt{DBSCAN} algorithm \citep{dbscan}, which was already applied to the identification of stellar groups in Orion by \citet{cabdinis08}, by avoiding the need for a single global density
threshold. Instead, it produces an augmented ordering of each object in
the dataset, together with the reachability distance of each point. This
ordering retains information about the clustering structure across a
broad range of density scales, making it particularly suitable for
astrophysical datasets with complex and hierarchical substructure.

We used the implementation provided by the \texttt{scikit-learn}~1.7.1
library \citep{scikit}. The method requires the specification of a
single parameter, MinPts, which is the minimum number of neighbours
required for a point to be considered a core point. In practice, MinPts
sets the smallest cluster size that can be detected and controls the
algorithm's sensitivity to noise. For each source, the algorithm
computes:
\begin{itemize}
\item the core distance: the distance to its MinPts-th nearest
      neighbour;
\item the reachability distance: the minimum density threshold at which
      it becomes density-reachable from another point;
\item the cluster-ordering: a reordering of the dataset such that
      consecutive objects in the order are spatially close at some
      density level.
\end{itemize}

As formally described by \citet{optics}, the algorithm returns an
ordering from 1 to the total number of sampled stars $n$, together
with reachability values. Plotting reachability against the ordering
produces the reachability plot. Valleys in this plot correspond to
dense, mutually reachable subsets, while ridges mark transitions between
groups. In short, the reachability plot gives the representation of the
clustering hierarchy within the data produced by \texttt{OPTICS}.

We ran \texttt{OPTICS} in the five-dimensional space offered by the
\textit{Gaia} data, that is, on sky positions $\alpha$ and $\delta$, proper
motions $\mu_{\alpha}^{*}=\mu_{\alpha}\cos\delta$ and $\mu_\delta$, and parallax $\varpi$.
For comparison, we also ran \texttt{OPTICS} on the heliocentric Galactic
Cartesian coordinates $X$, $Y$, $Z$ and tangential velocities $v_l$, $v_b$. The
two parametrisations return the same sub-populations with a 93\% median
fraction of common membership. We
applied a pre-selection to the \textit{Gaia} data and only searched for clusters
within the following ranges: $-10 < \mu_{\alpha}^{*} < 4.5$,
$-8 < \mu_\delta < 7$, $2 < \varpi < 3.5$, and
$\texttt{parallax\_over\_error} > 5$. The median parallax uncertainty of the members selected in this way is
0.068\,mas (16th--84th percentiles 0.030--0.154\,mas), corresponding to $\approx11$\,pc at
400\,pc. Twenty of the 25 sub-populations have median parallaxes between 2.23
and 2.89\,mas (346--449\,pc), the depth of the complex, and the closest pair
differs by 0.0013\,mas: within Orion the groups are set apart kinematically,
while the parallax rejects fore- and background stars and isolates the five
groups at $\approx300$\,pc. Following the recommendations of
\citet{optics}, we adopted MinPts\,=\,30, which is a realistic
assumption of stars for a cluster in the Orion region, and balances noise suppression and sensitivity to genuine
over-densities. Spurious valleys are suppressed instead at the
extraction stage, through the depth threshold $d_{\rm cl}$ calibrated on the
simulated catalogue (Sect.~\ref{sec:extraction}). The astrophysical reality of each
extracted sub-population is assessed a posteriori through the validation
diagnostics presented in Sect.~\ref{sec:validation}.

\begin{figure}
\centering
\includegraphics[width=\hsize]{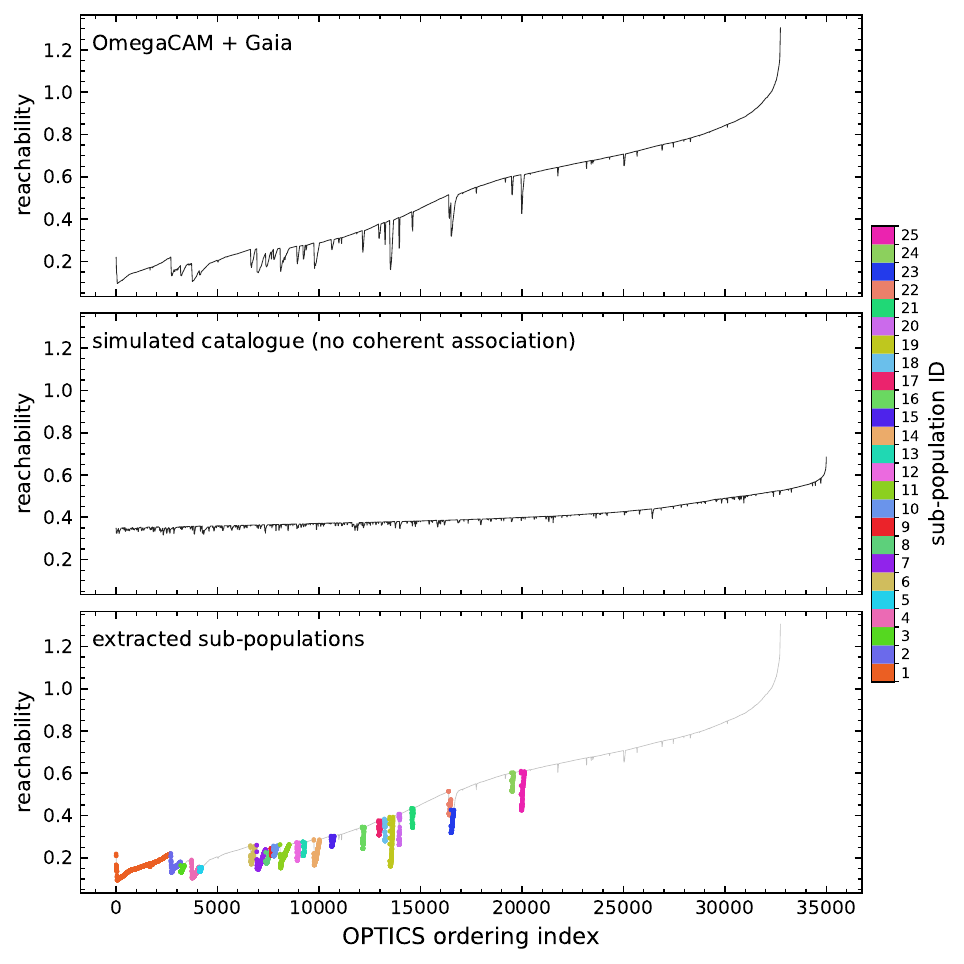} 
\caption{OPTICS reachability plots for the OmegaCAM+\textit{Gaia} data (top panel)
and the simulated catalogue (middle panel; the simulated catalogue is
described in Sect.~\ref{sec:extraction}). In the bottom panel the
different sub-clusters are colour-coded by cluster ID over the
reachability plot, on a discrete colour bar in which neighbouring IDs
are given contrasting colours. The upper two panels share the same vertical
scale.}
\label{fig:reachability}
\end{figure}

We present in Fig.~\ref{fig:reachability} the reachability plot obtained
from the final catalogue (top panel). Several valleys and dips are
clearly visible against a flat ``continuum''. Valleys correspond to
stellar aggregates in the 5D space, which are separated from the smooth
distribution of Galactic fore/background stars. The same construction
applied to a catalogue built to contain no kinematically coherent association
(middle panel, Sect.~\ref{sec:extraction}) produces no comparable valleys. The
reachability plot therefore provides a one-dimensional representation of the
hierarchy of over-densities present in the data, which is not reproduced by an
unstructured distribution.

\subsection{Extraction of sub-clusters}
\label{sec:extraction}

While \texttt{OPTICS} provides the cluster-ordering and reachability distances,
the identification of distinct groups still requires an additional step.
Instead of relying on the default scikit-learn extraction routines, we
developed a custom algorithm following the approach recommended by
\citet{optics}. The algorithm follows the definition of the
reachability plot and identifies significant valleys (low reachability
regions) in it, which correspond to dense stellar sub-groups in the 5D
space provided by the \textit{Gaia} data.

The cluster extraction algorithm operates through a two-phase valley
detection approach. It begins from the lowest point in the ordering axis
and progressively identifies descending segments where the reachability
distance continuously decreases or remains constant. This captures the
initial descent into a density valley. From the valley bottom, the
algorithm continues to include points during the ascent phase, but only
while the current reachability value remains below $(1+\xi_{\rm cl})$ times
the next point's reachability value (which prevents the inclusion of steep
ascents) and does not exceed the initial valley entry point.

The entry point is the highest reachability any member of the valley may
have, that is, the density threshold at which the sub-population is defined;
imposing it is equivalent to cutting the reachability plot at that threshold,
which recovers the density-based cluster at that level \citep{optics}. The
extracted sub-populations are therefore the dense cores of the groups, and
their richnesses are lower limits.

Identified valley segments are classified as significant clusters only
if 1) they contain at least $n_{\rm cl}$ data points, ensuring
statistical significance and rejecting noise-induced valleys; and 2) the
relative depth of the valley, defined as the fractional change in
reachability distance from entry to bottom, exceeds $d_{\rm cl}$.

Overall, we have hence three parameters that must be tuned to reliably
extract clusters while avoiding the identification of spurious valleys
as sub-populations, namely $\xi_{\rm cl}$, $n_{\rm cl}$, and
$d_{\rm cl}$. To quantitatively determine suitable values of these
parameters, we constructed a catalogue of simulated stars with assigned
astrometric properties. In particular, we assigned to each simulated
star $\alpha_{\rm sim}$ and $\delta_{\rm sim}$, proper motions
$\mu^{*}_{\alpha,{\rm sim}}$ and $\mu_{\delta,{\rm sim}}$, and parallax
$\varpi_{\rm sim}$ extracted from the \textit{Gaia} catalogue within the ranges
adopted to run \texttt{OPTICS} (Sect.~\ref{sec:optics}). The distributions of
$\alpha_{\rm sim}$, $\delta_{\rm sim}$, $\mu^{*}_{\alpha,{\rm sim}}$,
and $\mu_{\delta,{\rm sim}}$ are uniform, while $\varpi_{\rm sim}$ is
drawn to reproduce the parallax distribution of the real data. The total
number of simulated stars (35\,000) is comparable to that of the real
catalogue (32\,739). By
construction, the simulated catalogue does not contain kinematically
coherent associations, while preserving a realistic parallax
distribution.

We show in the middle panel of Fig.~\ref{fig:reachability} the
reachability plot obtained by running \texttt{OPTICS} on the simulated catalogue.
As explained, this plot is used to identify spurious dips in
reachability distance and to assess the minimum values of
$\xi_{\rm cl}$, $n_{\rm cl}$, and $d_{\rm cl}$ that can be adopted in
our cluster-extraction procedure to yield a null result (i.e.\ no
cluster detections). We found that the valley depth $d_{\rm cl}$ is the
parameter that mostly controls the spurious detections. Adopting $d_{\rm cl} \geq 0.11$, all false detections were removed. Neither $\xi_{\rm cl}$ nor
$n_{\rm cl}$ has an appreciable effect on the null result. We fixed
$d_{\rm cl} = 0.11$, $n_{\rm cl} = 30$ and $\xi_{\rm cl} = 0.13$. Applied to
the real data the same thresholds return 25 sub-populations.

\begin{figure}
\centering
\includegraphics[width=\hsize]{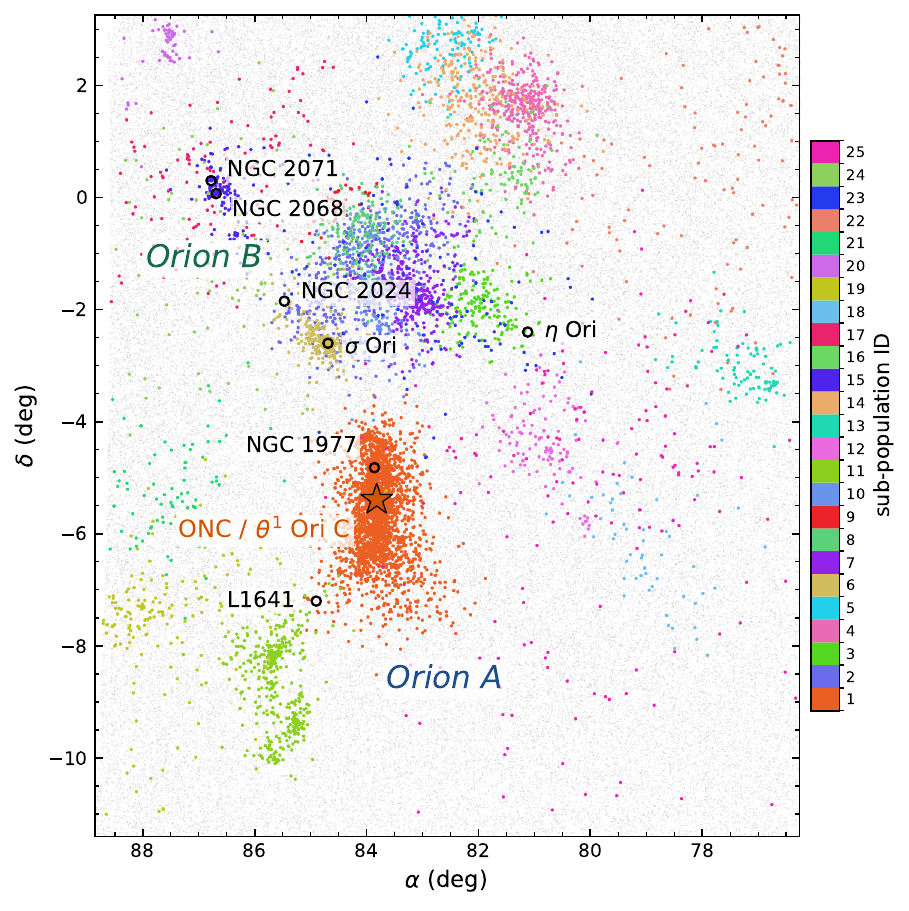} 
\caption{Sky distribution of the sub-clusters found in the data using
\texttt{OPTICS}. Grey points are the full catalogue; coloured points are the
sub-cluster members, on the same discrete colour bar as
Fig.~\ref{fig:reachability}. Labels, open circles and the star mark the same
regions as in Fig.~\ref{fig:sky}.}
\label{fig:skyclusters}
\end{figure}

With this approach, we identified 7158 stars, members of the Orion complex,
divided into 25 sub-populations. Of these, 6722 have the complete
photometric and astrometric information required in the following sections and
constitute the sample analysed in the remainder of this paper. The astrophysical reality of these sub-populations is assessed through the validation diagnostics of Sect.~\ref{sec:validation}. In the bottom panel of
Fig.~\ref{fig:reachability} we show in different colours the dips in the
reachability plot corresponding to the different sub-clusters, whose
distribution on the sky is presented in Fig.~\ref{fig:skyclusters}.

\section{The Orion A and B sub-populations}
\label{sec:subpops}

Once the extraction of the sub-clusters is performed, we must assess
that the extraction is scientifically solid. The basic assumption is
that the extracted stellar population of each group is kinematically
coherent in the 5D parameter space used by \texttt{OPTICS}. A fully independent
assumption is that the stellar population within a given sub-population
is coeval as a consequence of an individual and fairly (within
1--2\,Myr) instantaneous event of star formation within the Orion
Complex.

\subsection{Reddening map}
\label{sec:reddening}

As a first step, we used $J$, $H$, and $K_s$ photometry from the Two
Micron All-Sky Survey \citep[2MASS;][]{2mass} to build an
extinction map over the area covered by the data. We used \texttt{TOPCAT}
\citep{topcat} to assign the 2MASS magnitudes to all the objects
contained in the \textit{Gaia} data within 12\,deg from the ONC. We then used
only the objects in a parallax range $2 < \varpi < 3.5$ (i.e. the range
covered by Orion) to build the reddening map.

The method follows the classical colour--colour diagram technique
\citep[e.g.][and references therein]{red25}. For each star, the
observed colours $(J-H)_{\rm obs}$ and $(H-K_s)_{\rm obs}$ were computed
and compared to a reference locus of intrinsic stellar colours derived
from the theoretical atmosphere models of \citet{baraffe2015}, transformed
into the 2MASS system. The minimum-distance projection of each star onto
the intrinsic locus provided an estimate of its intrinsic colours, from
which the colour excesses $E(J-H)$ and $E(H-K_s)$ were determined.
These excesses were converted into extinction values $E(B-V)$ using the
near-IR extinction law of \citet{cardelli1989} with a standard value of
$R_V = 3.1$. To mitigate uncertainties, the final $E(B-V)$ for each star
was taken as a weighted average of the two colour-based estimates, with
greater weight given to the $J-H$ colour excess.

A quality-filtering step excluded stars with anomalous positions in the
colour--colour diagram, extremely red colours inconsistent with the
adopted stellar locus, or negative extinction estimates. The resulting
clean sample provided robust extinction estimates on the field covered
by the \textit{Gaia} data, which by design covers the OmegaCAM dataset. Finally, the
extinction values were spatially interpolated to produce a
two-dimensional extinction map of Orion.

For each member of the 25 sub-populations, the extinction $A_V$ was
then evaluated from the map at the star's position. The resulting
per-star extinctions span $A_V$ from 0 to 6\,mag across the sub-population complex. 
As expected, stars belonging to cluster 1 (i.e. the ONC) show the highest stellar 
extinction, with $A_V$ up to 6 mag while the bulk of the remaining sub-populations is confined to
$A_V \lesssim 1$\,mag. This is in qualitative agreement with the values of \citet{redmap11}.

\subsection{Validation plots and isochronal ages}
\label{sec:validation}

Once the extinction is known, we can build reddening-corrected CMDs for
each cluster in the absolute $M_{r,0}$ vs. $(r-i)_0$ plane. As previously
described, the OmegaCAM data provide multi-band $r$, $i$, and \Ha\
photometry. In order to estimate the absolute $M_{r,0}$
for each star, we calculated the distance in parsecs by directly
inverting the \textit{Gaia} parallax. The inversion is justified because we only
retained stars with $\texttt{parallax\_over\_error} > 5$
(Sect.~\ref{sec:optics}; \citealt{ONKin24}). The mass and age of the stars were
derived from isochrone fitting in the dereddened $M_{r,0}$ vs.
$(r-i)_0$ CMD, using the models from the Pisa stellar evolutionary code
\citep{pisa} at solar metallicity as theoretical isochrones. For
comparison, we also derived stellar ages using the models of
\citet{baraffe2015} available in the \textit{Gaia} photometric system.

\begin{figure*}
\centering
\includegraphics[width=\hsize]{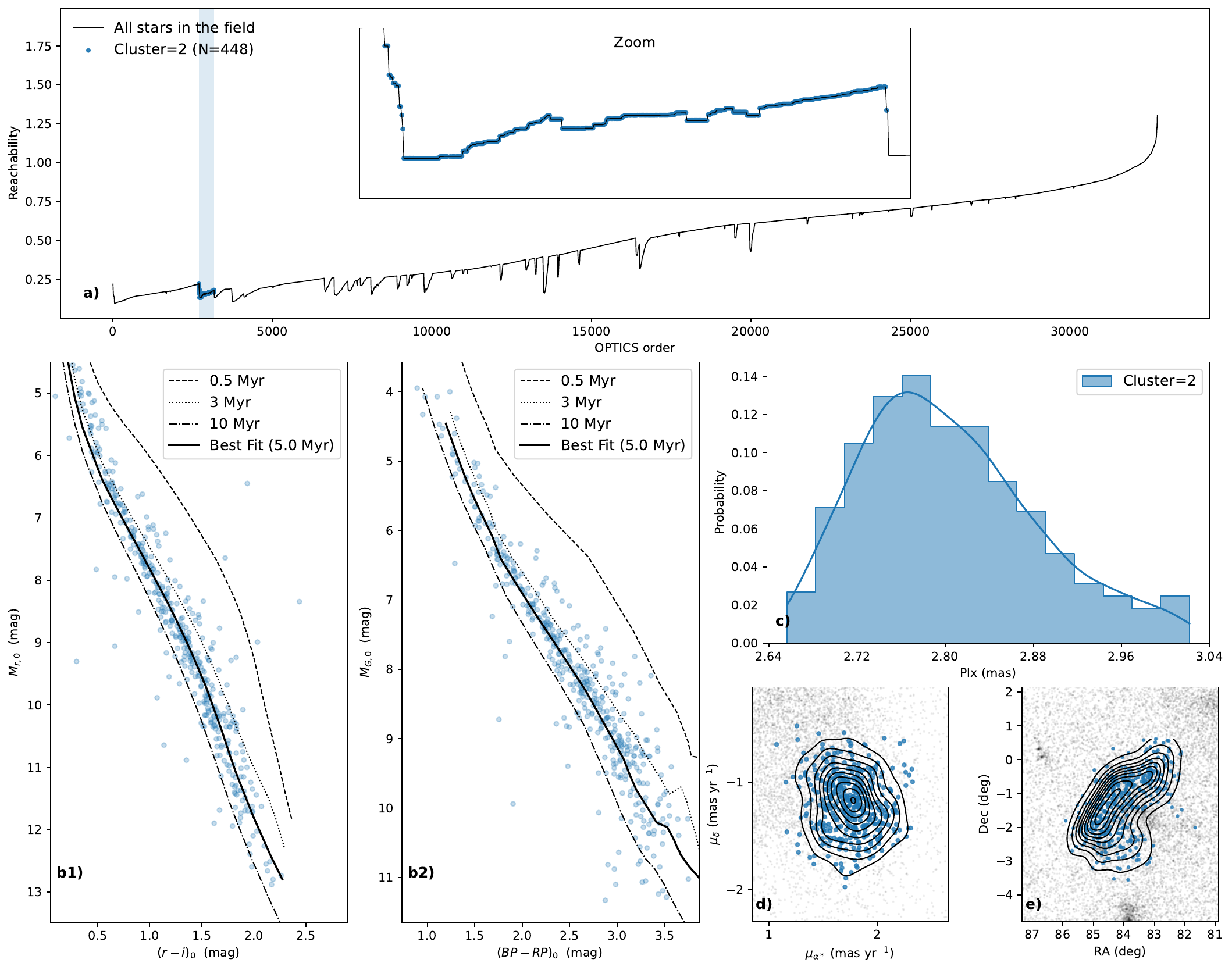} 
\caption{Reachability plot (a), absolute optical CMDs using OmegaCAM (b1)
and \textit{Gaia} (b2) magnitudes with \textit{Gaia} parallax, distribution of parallaxes
(c), $\mu^{*}_{\alpha}$ and $\mu_{\delta}$ (d), and sky positions (e) of
sub-population number 2.}
\label{fig:valid2}
\end{figure*}

We show in Fig.~\ref{fig:valid2} a series of diagnostic plots made using stars within the sub-population with idcl=2. For clarity, each
panel is labelled (a--e) and corresponds to a projection of
the same membership selection in different parameter spaces. Panel (a) shows the \texttt{OPTICS} reachability
curve for the full dataset (black line), plotted as reachability
distance versus \texttt{OPTICS} ordering index. Members of the sub-population are
highlighted as points overlaid on the same curve, and the extent of the
selected segment in ordering space is marked by a shaded vertical band
spanning from the minimum to maximum order index of the cluster members.
The inset (``Zoom'') provides a local view around the cluster interval
to demonstrate that the selected segment corresponds to a contiguous
``valley'' (i.e. locally low reachability), consistent with a genuine
over-density in the 5D space
$(X, Y, Z, v_l, v_b)$.

In panels (b1) and (b2) we show the extinction-corrected CMDs for the
selected members in the OmegaCAM and \textit{Gaia} photometric systems,
respectively. We show on the plot a few reference isochrones (0.5, 3,
and 10\,Myr) from the Pisa (b1) and Baraffe (b2) evolutionary codes and
the best-fitting isochrone corresponding to the age derived for the
cluster. If the stellar population of a given sub-population is coeval,
the members form a single, narrow pre-main-sequence locus that is
reproduced by one isochrone with only modest scatter mostly related to
photometric errors, residual extinction uncertainties, unresolved binaries~\citep[][]{age12} and veiling from accretion~\citep{lara25}.

In panel (c) we show the parallax distribution of the selected members,
constructed as a probability-normalised histogram (filled steps). We
also over-plot the kernel density distribution (blue curve). Ideally, we
expect a unimodal (Gaussian-like) parallax distribution in the case of a
single-depth population. Significant departures from a Gaussian shape
might indicate (i) residual contamination by field stars at different
distances, and/or (ii) genuine depth structure or overlapping
sub-populations along the line of sight. It is important to note that
the parallax errors in \textit{Gaia} do not follow a normal distribution and
depend strongly on the stellar magnitude.

To test whether any line-of-sight depth is resolved, we placed all members
of each sub-population at its inverse-variance weighted mean parallax and
resampled each star with its reported uncertainty. The width of the
resulting distribution, $\sigma_{\rm MC}$, is the spread that measurement
errors alone would produce for a population of zero depth. In all 25
sub-populations the observed width is smaller than this
($\sigma_{\rm obs}/\sigma_{\rm MC}=0.28$--$0.88$, median 0.53), so the
parallax spreads are fully explained by the uncertainties and no depth is
resolved. Because membership comes from a clustering in a space that
includes parallax, the observed spreads are truncated and cannot be used
to estimate the physical depth. We use them only to rule out resolved
depth, and no other result depends on them.

Finally, we show in panels (d) and (e) the distribution in proper-motion
space ($\mu^{*}_{\alpha}$ vs. $\mu_{\delta}$) and sky position (RA and
Dec) of the stars in the sub-population (blue points), on top of the
rest of the population in the OmegaCAM catalogue (grey). In addition,
contour lines trace a kernel-density estimate (KDE) of the member
distribution, highlighting the concentration and possible anisotropy.

By inspecting the plots shown in Fig.~\ref{fig:valid2}, we can conclude
that in the case of cluster 2 (idcl=2) the set of stars selected by the
reachability criterion (panel a) forms a well-defined and compact
sequence in the CMD (panels b1/b2), reproduced by a best-fit isochrone
of 5.0\,Myr (coherently from the Pisa and Baraffe models). In
cluster 2 the parallax distribution is not perfectly Gaussian, but no
multiple peaks are visible, while the distribution on the sky and in
proper motions is relatively compact and concentrated, supporting the
interpretation that the population shares a common motion.

\begin{figure*}
\centering
\includegraphics[width=\hsize]{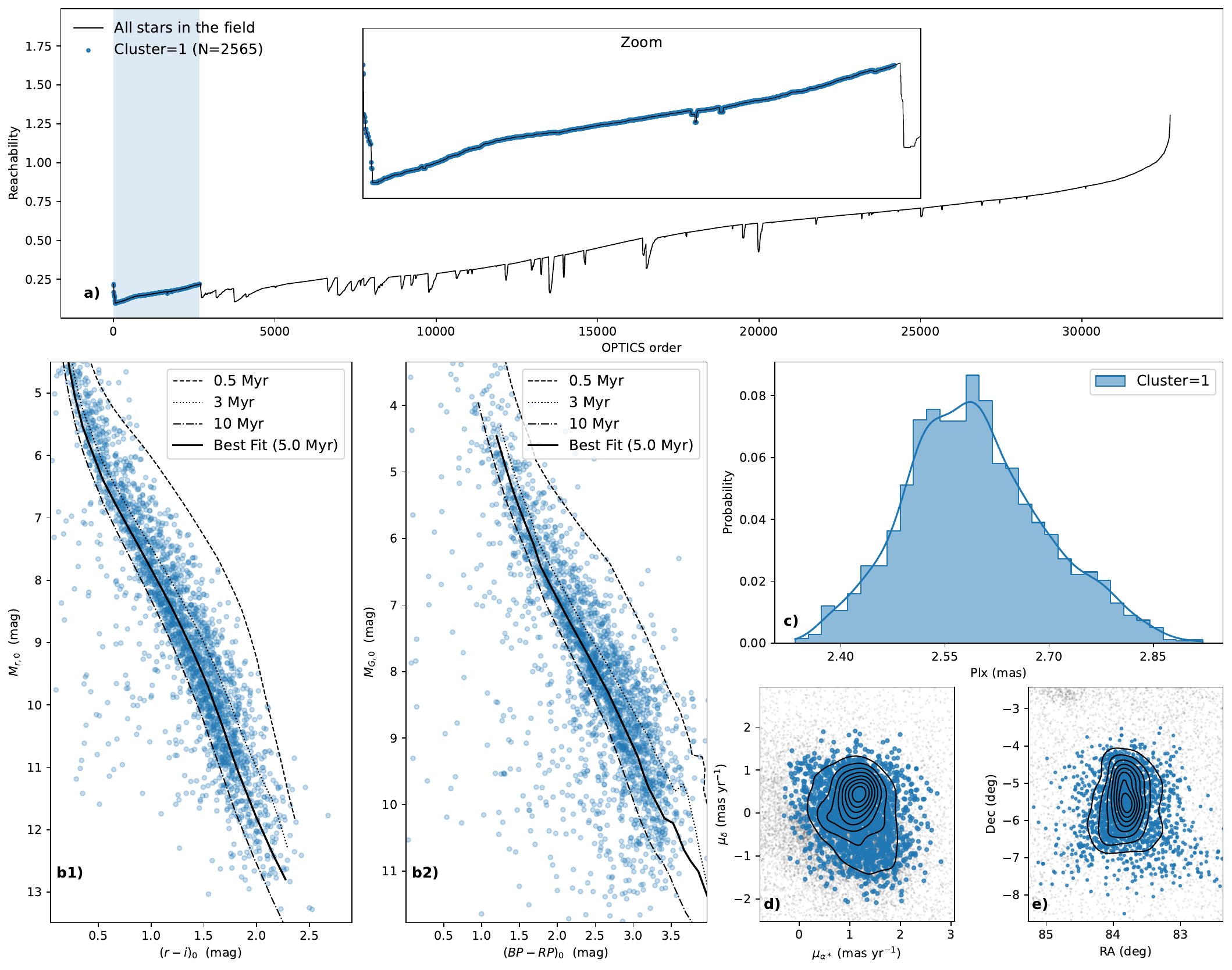} 
\caption{Same as Fig.~\ref{fig:valid2}, but for cluster 1 (the ONC).}
\label{fig:valid1}
\end{figure*}

For comparison, we show in Fig.~\ref{fig:valid1} the validation plots of
cluster 1 (i.e. the ONC). The cluster shows a broadened CMD sequence and
occupies a still compact but relatively large range of values in the proper-motion
panel. To establish whether the broadening exceeds the measurement
errors we forward-modelled the CMD width, perturbing a single sequence by the
measured photometric errors, the per-star extinction uncertainty, the distance
errors and an unresolved-binary fraction of 50\%. The observed width of
cluster~1 is 0.56~mag against a predicted 0.354~mag, bounded to
$[0.345,0.362]$~mag by its 2523 members; the other sub-populations exceed their
own predictions by a median of 1.4 times the corresponding interval. The
broadening of the ONC sequence is therefore not reproduced by the measurement
errors, in line with the age spread reported for the ONC from independent data
\citep{dario10,robberto13,koun18} and with the multiple sequences found in the
same field by \citet{becc17}. Moreover, the distribution of parallaxes (panel c) shows hints of
a double-peaked distribution. We cannot exclude that cluster 1 might be
further separated into sub-components. We stress here that, while \texttt{OPTICS}
can reveal the presence of small sub-structures in reachability space,
the astrophysical meaning of additional sub-peaks (or sub-valleys) must
be validated against the measurement precision and intrinsic covariance
of \textit{Gaia} DR3 astrometry. For this reason, we tested the statistical
meaning of the cluster extraction through a simulated catalogue with
flat distributions in 5D (Sect.~\ref{sec:extraction}). Likely, the
combination of the effective distance ($\approx 400$\,pc), the high
stellar density within the ONC, and the strong presence of variable
background due to the photoionised and dense interstellar medium (ISM)
leads to a reduced astrometric accuracy of \textit{Gaia} DR3 in this area, which
does not make it possible to separate cluster 1 into smaller groups with \texttt{OPTICS}.
We hence treated cluster 1 as one single sub-population. 
We report in Table~\ref{tab:subpops} a summary of
the properties of the clusters, sorted by increasing age of the stellar
population. Over the 22 sub-populations younger than 16~Myr, the formal uncertainty on
the age has a median of 0.5~Myr (range 0.15--1.7~Myr), against the
2.5--12.8~Myr they span, while the dispersion of the individual stellar ages
within a group, $\sigma_t$, has a median of 2.7~Myr (range 1.3--13.5~Myr) and
exceeds the 0.3~Myr median spacing between consecutive sub-populations.

\section{Selection of bona fide accretors}
\label{sec:accretors}

One of the most important scientific goals of the ADHOC survey is to use
the narrow-band \Ha\ photometry to identify, in a homogeneous way, the
PMS stars whose disc is still actively accreting gas onto the central
object. To this aim, we used the multi-band photometry from OmegaCAM to
isolate stars with excess \Ha\ emission, which is a known signature of
ongoing accretion in PMS stars \citep[e.g.][]{hartm16,fiorellino25}.

\begin{figure}
\centering
\includegraphics[width=\hsize]{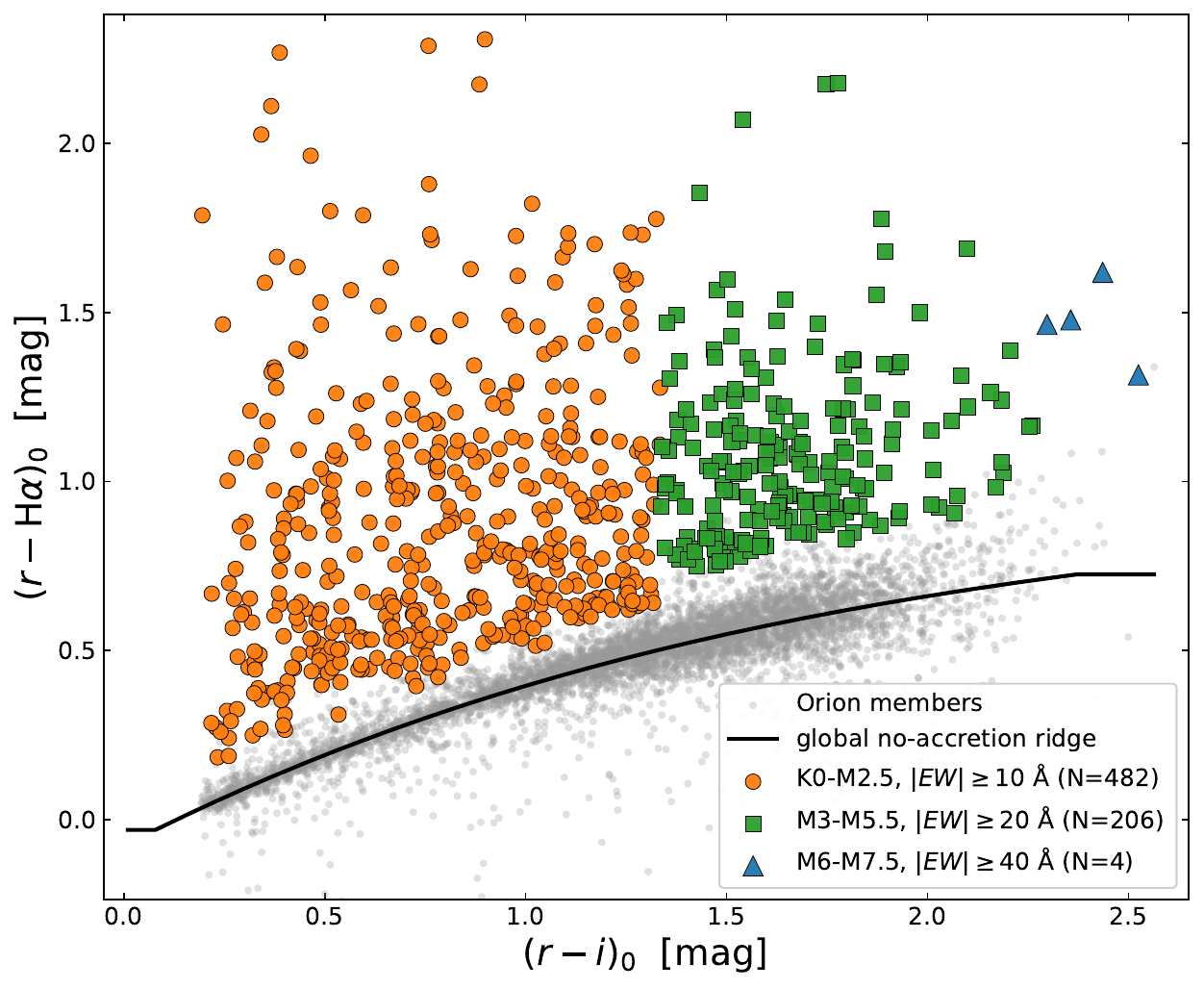}
\caption{Dereddened $(r-\mathrm{H}\alpha)_0$ vs. $(r-i)_0$ colour--colour diagram of
the members of Orion A and B (grey points). The solid black curve
identifies the no-accretion reference ridge. Stars exceeding the
spectral-type-dependent EW(H$\alpha$)\ thresholds of \citet{w&b03}
(bona fide accretors) are highlighted according to their spectral-type
bin: orange circles (K0--M2.5, $|$EW(H$\alpha$)$| \geq 10$\,\AA), green squares
(M3--M5.5, $\geq 20$\,\AA) and blue triangles (M6--M7.5, $\geq
40$\,\AA).}
\label{fig:ridge}
\end{figure}

Following a well-established approach already adopted within the VPHAS+
survey \citep[e.g.][]{kalari21}, we show in Fig.~\ref{fig:ridge} the
distribution of the Orion A and B members in the $(r-\mathrm{H}\alpha)_0$ versus
$(r-i)_0$ colour--colour diagram (CCD; grey points). Each magnitude has been
corrected for extinction using the reddening map defined in
Sect.~\ref{sec:reddening}. The black solid line shows the mean ridge
line defining the locus of stars with no \Ha\ excess emission.
Stars with bright \Ha\ excess from ongoing accretion shift
upward in the diagram (the \Ha\ magnitude brightens, so $(r-\mathrm{H}\alpha)$
increases) and are detected as outliers above the ridge (coloured points
in the figure).

As extensively shown in the literature
\citep[e.g.][]{demarchi10,kalari19}, the \Ha\ excess estimated using
multi-band photometry can be used to calculate the \Ha\ equivalent width
(EW(H$\alpha$)). For each star we measured the \Ha\ excess
$(r-\mathrm{H}\alpha)_{\rm excess}$ relative to the empirical ridge along $(r-i)_0$.
The narrow-band excess was converted into a photometric estimate of the
\Ha\ equivalent width in \AA\ using Eq.~(1) from \citet{kalari19}:
\begin{equation}
EW(\mathrm{H}\alpha) = W \times \left[1 - 10^{0.4\times(r-\mathrm{H}\alpha)_{\rm excess}}\right],
\label{eq:ew}
\end{equation}
where $W$ is the rectangular bandwidth of the \Ha\ filter. We measured $W = {\rm RW}_{\rm eff}(\mathrm{H}\alpha) = 109.1$\,\AA\ directly from the transmission curve of
the actual OmegaCAM \Ha\ filter (NB\_659) used for the ADHOC
observations. We adopted the
spectroscopic sign convention $EW(\mathrm{H}\alpha) < 0$ for emission.

The availability of EW(H$\alpha$)\ makes it possible to distinguish stars undergoing
mass accretion from a circumstellar disc from stars with active
chromospheric activity. Accretion and chromospheric activity both produce an \Ha\
emission line in the spectra of PMS stars. Still, it is established that
the chromospheric \Ha\ emission in PMS stars rises strongly with later
spectral type \citep{Stelzer2013}. In particular, \citet{w&b03}
suggested spectral-type-dependent EW thresholds that can be used to
safely distinguish \Ha\ excess emission genuinely due to ongoing
accretion from that of an active chromosphere. Following the
\citet{w&b03} classification, we identified a star as a bona fide
accretor if its emission EW exceeds the spectral-type (ST) thresholds of
-10, -20, and -40\,\AA\ in the K0--M2.5, M3--M5.5, and M6--M7.5 ranges,
respectively. Originally \citet{w&b03} assigned a
limit of 3\,\AA\ to isolate accretors in the range K0--K5 (i.e. the
hottest STs reached by the OmegaCAM catalogue). Since it has been shown
in previous works that the accuracy of the photometric determination of
EW(H$\alpha$)\ drops for stars with \Ha\ emission fainter than 10\,\AA\
\citep[e.g.][]{iphas11}, we extended the 10\,\AA\
selection towards the hottest stars. 

We assigned the ST of each star from its dereddened colour
$(r-i)_0$, and not from the effective temperature of its individual best-fit
isochrone. The reason is that accretion veiling adds continuum emission,
which makes an accreting star bluer and brighter, so that the isochrone fit
places it at an apparently older age and a different temperature~\citep[][]{lara25}. We measured
this effect directly on our data: the ratio between the age of the individual
fit and the age of the parent sub-population has a median of $-0.03$ dex for
the non-accreting stars, $+0.08$ dex for the bona fide accretors, and up to
$+1.3$ dex for the most strongly veiled ones. 
We built the relation between $(r-i)_0$ and $T_{\rm eff}$ using only the stars
with no significant H$\alpha$ excess, whose temperature is not affected, and
we then used it to convert the White \& Basri temperature limits into limits
in colour: $0.19\le(r-i)_0<1.34$ for K0--M2.5, $1.34\le(r-i)_0<2.27$ for
M3--M5.5, and $(r-i)_0\ge2.27$ for M6--M7.5. Overall, the classifications performed with this method agree with the conversion of the $T_{\rm eff}$ from the best-fit Pisa isochrone into ST using the table of~\citet{peac13} for
95\% of the stars, and for 91\% of the veiled ones. We stress that veiling
also moves a star blueward in $(r-i)_0$, so the ST of a strongly
accreting star remains uncertain. The approach hence safely selects bona fide accretors and we do not make any further use of the ST in this paper. For the same reason we do not convert the H$\alpha$ excess into mass accretion rates here, nor quote a sensitivity limit in $\dot{M}_{\rm acc}$. Mass accretion rates and sensitivity limits both require an accurate evaluation of the impact of the veiling on the optical colours themselves \citep{lara25}. The mass accretion rates across Orion~A and B will be presented in a forthcoming paper based on that analysis.

We show in Fig.~\ref{fig:ridge} the identification of bona fide accretors on the CCD, with
different markers for the different ST regimes. Of the 6722 members, 6564 have a spectral type in the K0--M7.5
range, a valid H$\alpha$ measurement, and
lie within the colour range covered by the ridge (``usable'' sample). Among them, 3935 lie above the ridge, 907 exceed the White
\& Basri thresholds, and 692 exceed it by more than 1$\sigma_{EW}$, where $\sigma_{EW}$ (median 6\,\AA) propagates the ridge and photometric uncertainties through the EW conversion. These 692 objects are our bona fide accretors. 

\section{The accretor fraction and the gas-disc dispersal timescale}
\label{sec:clock}

In the previous section we used the OmegaCAM photometry to identify the
population of bona fide PMS accretors within each kinematically confirmed
sub-population of Orion~A and B. We can now investigate how the fraction of PMS
stars undergoing mass accretion from a protoplanetary disc ($f_{\rm acc}$)
evolves with time. Since the H$\alpha$ excess in PMS stars is an indicator of
ongoing gas accretion, $f_{\rm acc}$ traces the survival of the accreting inner
gas disc, which is physically distinct from the survival of the inner dust disc
traced by infrared excess \citep[][hereafter F10]{fedele10}.

\subsection{Measuring the gas dispersal timescale}
\label{sec:measure}
\begin{figure}
\centering
\includegraphics[width=\hsize]{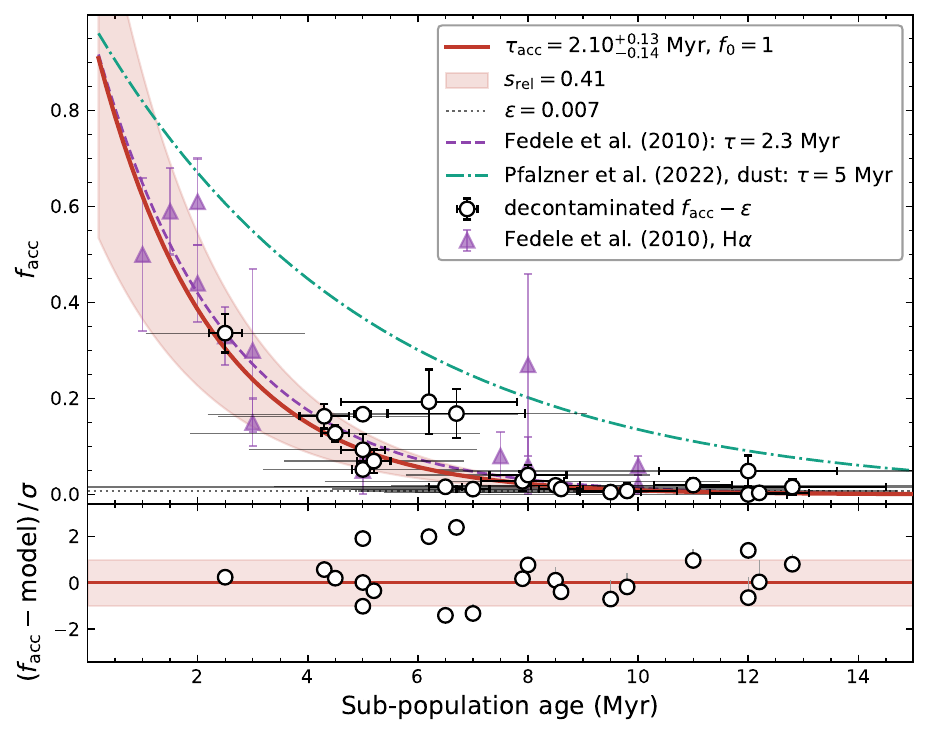}
\caption{%
Top panel: bona fide accretor fraction as a function of sub-population age.
Open black circles are the fractions
decontaminated by the contamination floor ($\epsilon$; dotted line). The red curve is the exponential fit of Eq.~\ref{eq:facc}
with $f_0=1$, and the shaded band its intrinsic scatter $s_{\rm rel}f_{\rm acc}$. Horizontal bars show the uncertainty on the sub-population age (caps) and the dispersion of the individual stellar ages within it (thin line). The
three sub-populations older than 16~Myr that define $\epsilon$ are not shown. Purple triangles and the dashed
curve show the cluster sample and fit of F10 ($\tau=2.3$~Myr); the
dash-dotted curve is the infrared-based dust-disc relation of
\citet{pfalzner22} ($\tau\approx5$~Myr).
Bottom panel: residuals from the best-fit relation, normalised by
$\sigma=\sqrt{\sigma_{\rm stat}^{2}+(s_{\rm rel}f_{\rm acc})^{2}}$; the shaded band
marks $\pm1\sigma$.}
\label{fig:facc_age}
\end{figure}

We estimated $f_{\rm acc}$ in each sub-population as $N_{\rm acc}/N_{\rm use}$,
where $N_{\rm acc}$ is the number of bona fide accretors and $N_{\rm use}$ the
number of usable stars (i.e. objects with $r$, $i$ and H$\alpha$ magnitudes and
a spectral type in the K0--M7.5 range). We show in Fig.~\ref{fig:facc_age} the distribution of $f_{\rm acc}$ against
the sub-population age. 

Clearly, the youngest sub-populations show the highest
fractions of accretors, while after $\sim5$~Myr the fraction drops below
$\sim5\%$ for most sub-populations. We found that the sub-populations 22, 23 and 25 (not plotted in the figure) show $f_{\rm acc}\approx0.007\pm0.006$ despite being older than
16~Myr (Table~\ref{tab:subpops}). These sub-populations display a very sparse distribution
on the sky, extending well beyond the field covered with the OmegaCAM data,
which makes their stellar population incompletely sampled in our
OmegaCAM+\textit{Gaia} combined dataset. At the same time they are located at a median
distance of $\sim300$~pc, hence much closer than the main Orion Nebula
population. Finally, their few candidate accretors fall only marginally above
the selection threshold and, given the age of these sub-populations, it is
likely that the excess H$\alpha$ emission of these few stars comes from
chromospheric activity. We hence interpreted $\epsilon=0.007\pm0.006$ as an
empirically measured rate at which chromospherically active stars, photometric
outliers and a small number of remaining non-members contaminate our selection
of bona fide accretors. As described in Sect.~\ref{sec:accretors}, the bona fide accretors are the
stars that pass the \citet{w&b03} thresholds separating accretion from
chromospheric activity. These thresholds depend on spectral type and are
calibrated on the $\sim$1--2~Myr population of Taurus-Auriga. Hence $\epsilon$ is the small residual that survives that selection. We subtracted $\epsilon$ from every sub-population,
propagated its uncertainty into all the error bars, and excluded the three old
sub-populations from the fit. Throughout the rest of this section, and in
Fig.~\ref{fig:facc_age}, the accretor fractions of the remaining 22
sub-populations are therefore quoted decontaminated. 

We modelled the decline of the decontaminated fractions with an exponential,
\begin{equation}
f_{\rm acc}(t) = f_0 \, e^{-t/\tau_{\rm acc}} .
\label{eq:facc}
\end{equation}
Following F10, we adopted $f_0=1$. When $f_0$ is left free within its
physical range ($f_0\le1$), the maximum-likelihood solution lies at the
upper limit, so fixing it at unity does not change the fit. This amounts to
assuming that every star accretes above the \citet{w&b03} threshold at
birth, which is an extrapolation, since the youngest sub-population observed in our work is
2.5~Myr old. The best fit was obtained with
$\tau_{\rm acc} = 2.10^{+0.13}_{-0.14}\ {\rm Myr}$, 
in very good agreement with the value $\tau^{\rm F10}_{\rm acc}=2.3$~Myr of F10.
The fit includes an intrinsic scatter proportional to the model value,
$\sigma=s_{\rm rel}f_{\rm acc}$ with $s_{\rm rel}=0.41$, which the data prefer
over a constant term ($\Delta{\rm AIC}=11.3$): sub-populations of the same age
differ by a fixed fraction of their accretor fraction rather than by a fixed
amount.

The result does not depend on the contamination correction. If we fit
the observed fractions instead of the decontaminated ones, we obtain
$\tau_{\rm acc}=2.34$~Myr (68\% confidence interval 2.17--2.64~Myr), well
within the uncertainty of our best value. The timescale is set mainly by
the youngest sub-populations. The median fractional uncertainty on
$f_{\rm acc}$ is 16\% below 6~Myr and 129\% beyond 9~Myr. If we restrict the
fit to $t<6$~Myr, we obtain $\tau_{\rm acc}=2.34$~Myr (68\% confidence
interval 2.03--3.06~Myr), consistent with the best-fit value.

The result is also robust against the main assumptions of the fit. Fixing $f_0$ at 0.9, 0.7 and 0.3 gives
$\tau_{\rm acc}=2.18$, 2.38 and 3.22~Myr. Even assuming a lower $f_0$ the timescale becomes longer, but it never reaches the
$\approx5$~Myr of the infrared relation, and the AIC always favours $f_0=1$.

We also tested the robustness of the result under the hypothesis that the chromospheric activity may be stronger at young ages, which would imply an increase of $\epsilon$. Increasing $\epsilon$ by
a factor of ten below 5~Myr gives $\tau_{\rm acc}=2.10$~Myr. The steepest
physically allowed age-dependent floor, which would make 98\% of the
accretors in the youngest sub-population chromospheric, gives 1.79~Myr, hence making in
both cases the timescale become shorter.

Finally, we included the age uncertainties in the fit as an
$x$-error, through the term $(f_{\rm acc}/\tau_{\rm acc})^2\sigma_t^2$.
Using the uncertainty on the mean age of each group leaves the result
unchanged at 2.10~Myr. Using the full dispersion of the individual stellar
ages gives 2.02~Myr (68\% confidence interval 1.76--2.51~Myr). This second
case overestimates the uncertainty, because that dispersion is dominated by
the measurement errors on single stars.

We also tested whether the data require a more complex function than a
simple exponential. We fitted a stretched exponential
$f_0\exp[-(t/\tau)^\beta]$, a power law $f_0(1+t/\tau)^{-a}$ and a sigmoid
$f_0/[1+(t/\tau)^{a}]$, all with $s_{\rm rel}$ free. The four models are
statistically indistinguishable ($\Delta{\rm AIC}\le3.2$). The stretched
exponential gives $\beta=1.14$ (68\% confidence interval 1.10--1.77), so the
decline may be slightly steeper than exponential. However, the extra
parameter is not justified: the simple exponential is favoured by
$\Delta{\rm AIC}=1.1$. We conclude that an exponential is an adequate
description of our data.

The comparison with the H$\alpha$ spectroscopic study of F10 is the important
result of this section. We show their cluster sample and their fit in
Fig.~\ref{fig:facc_age}. To make the comparison independent of the fitting
method, we also refitted their 21 clusters with the same likelihood used here,
and we obtained $\tau_{\rm acc}=2.14$~Myr with a 68\% confidence interval
$[2.00,3.06]$~Myr. The two determinations differ by $0.1\sigma$, meaning that they are fully consistent. We note here that F10 and our work cover overlapping spectral ranges (K0--M5 for F10 and K0--M7.5 here). Only four of our bona fide accretors, among 26 usable members, fall in the M6--M7.5 bin. The important difference is that our study is done on a fully homogeneous sample of stars whose membership is established robustly using
\textit{Gaia} DR3 astrometry over a large area of the Orion complex.

We also show in Fig.~\ref{fig:facc_age} the nearby-cluster ($d<200$~pc),
IR-based disc-fraction relation of \citet{pfalzner22}, described as a
one-parameter exponential fit $f_{\rm disc}(t)=e^{-t/5.0\,{\rm Myr}}$. We want
to stress here that the decrease of the disc fraction traced by H$\alpha$, as we
do in this work, and the IR-based function trace two physically distinct stages
of disc evolution. The \citet{pfalzner22} relation measures the survival of the
inner dust disc through near- to mid-IR excess, while our H$\alpha$-based
fraction traces ongoing gas accretion onto the star.

\subsection{Unexplained scatter}
\label{sec:scatter}
We looked for a property of the sub-population that could suggest a possible origin of the intrinsic scatter $s_{\rm rel}$ measured above. For every
sub-population we computed the  residual of the fit in units of the total uncertainty, $(f_{\rm acc}-f_{\rm model})/\sqrt{\sigma_{\rm stat}^{2}+(s_{\rm rel}f_{\rm model})^{2}}$ (lower panel of Fig.~\ref{fig:facc_age}) and we correlated it against several properties measured from the stars within each sub-population. The 26 tested properties are:
\begin{itemize}
\item Stellar-population properties (8): median mass; median mass above
$0.3\,M_\odot$; maximum mass; mass-function slope above $0.3\,M_\odot$;
richness; median $A_V$; the normalised median absolute deviation of $A_V$;
and the dispersion of the individual stellar ages within the
sub-population.
\item Structural properties (9): half-number radius; median and 90th-percentile
local fifth-neighbour surface density; outer density slope; EFF core radius
and EFF outer slope~\citep{elson87}; elongation; the mass-segregation ratio
$\Lambda_{\rm MSR}$~\citep{allis09}; and the structure parameter $Q$~\citep{cat04}.
\item Kinematic and geometric properties (9): internal proper-motion velocity
dispersion; radial-velocity dispersion; expansion coefficient $\mathrm{d}v_R/\mathrm{d}R$;
velocity anisotropy $\sigma_T/\sigma_R$; peculiar velocity; crossing time;
number of crossing times elapsed; line-of-sight depth; and median distance.
\end{itemize}

None of the 26 properties predicts the residual. In particular
neither the median extinction nor its dispersion, and neither the age nor its
within-group dispersion, correlates with it ($\rho=+0.03$, $p=0.91$ for the
age dispersion). We report that the strongest Spearman rank correlation of the whole search has $p=0.027$, but the same search on random reshufflings of the residuals returns a value at least that small in 67\% of cases.
In general, we found no evidence that the particular position of the sub-populations  above or below the relation correlates with the central concentration, degree of mass segregation, or expansion rates.

\citet{rott26} used \texttt{SigMA}~\citep{sigma23a} to study the stellar population in Orion. They isolate 47 sub-populations in the Orion complex and find that the cluster extinctions decay with age as
$A_V=1.8\,e^{-t/4.5\,{\rm Myr}}$. The authors interpret the excess of a group over that
relation as a measure of how much natal material it has retained for its age.
That excess does not predict our residuals ($\rho=+0.06$, $p=0.81$), and the
sub-populations that contain the clusters they identify as still embedded do not
deviate in our $f_{\rm acc}$ analysis. The scatter is hence not set by how much
gas a sub-population has kept. Two possible partial explanations remain valid. First, part of the spread can be related to the uncertainties in the clusters' age. Adopting the PARSEC ages from~\citet{rott26} for the sub-populations in common with this work reduces
$s_{\rm rel}$ from $0.42$ to $0.34$ and the residual scatter from $0.046$
to $0.030$, although with 21 sub-populations in common (the 23 with a counterpart without the two old sub-populations that we exclude from the fit) this is not significant.
Consistently, sub-population 20, one with the largest positive residuals, is
independently flagged by \citet{rott26} as having an unreliable
age--extinction fit. Second, the scatter can be related to residual false membership which might vary from group to
group. \citet{rott26} measure a mean field contamination of 5.9--10.4\%
in their own census. Distinguishing between these scenarios requires a source-level comparison of memberships. We therefore report here the spread around
our best-fit model as a measurement without an identified cause. We can neither confirm nor exclude that it is set by the
formation history, and the improved astrometric properties from the \textit{Gaia} Data Release 4 will provide the right dataset to further investigate the topic.
 
\subsection{Systematics on the age scales}
\label{sec:systematics}

As noted by~\citet{pol26}, the choice of a particular set of isochrones has an important impact on the estimation of cluster's ages and hence on the evaluation of disc dissipation in young stellar populations. We report here that for the 23 sub-populations that have a counterpart among the \texttt{SigMA} clusters of
\citet{rott26}, the two age scales rank the same
(Spearman $\rho=+0.84$) but differ in normalisation: their PARSEC ages fitted to
the \textit{Gaia} CMD are a median factor 1.44 older than our PISA ages fitted to the
$(r,i)$ or the \textit{Gaia} CMD, and the offset grows with age, from a factor 1.27 below 8~Myr to
1.66 above it. Adopting their scale for the same accretion data moves
$\tau_{\rm acc}$ to $\approx3.2$~Myr.

We can test our age scale against a different set of models. As described in
Sect.~\ref{sec:validation}, we also fitted our members with the models of
\citet{baraffe2015} on the \textit{Gaia} photometric system. The two scales agree well:
the median ratio between the Baraffe and the Pisa ages is 1.00, and the two
rank the sub-populations in the same way (Spearman $\rho=+0.96$). The agreement
is equally good for the youngest sub-populations, the ones that set
$\tau_{\rm acc}$, where the median ratio is 1.02. Two different sets of models,
fitted on two different photometric systems, hence give us the same ages, which
indicates that the offset with the PARSEC ages is not produced by our fitting
method. We also note that the PARSEC isochrones are known to reproduce poorly
the low-mass stars \citep[e.g.][]{chen14,bra21}, which dominate our sample.

The choice of the age scale remains the
dominant source of uncertainty on $\tau_{\rm acc}$, and is larger than the
statistical error quoted above. Our estimation of $\tau_{\rm acc}$ agrees with
F10, and applying the PARSEC scale would move our points away from their
relation. We note however that the ages of F10 are also isochronal ages taken
from the literature, so this agreement shows that the two scales are consistent
with each other and cannot exclude a common shift of both.

\section{The accretor fraction in the ONC}
\label{sec:onc}

An interesting aspect that we can investigate is the presence of residual
environmental signatures on the distribution of $f_{\rm acc}$ towards the core
of the ONC. The massive OB stars at the centre of the Trapezium are sources of
strong far-ultraviolet emission \citep{Adams_2004} that can photo-evaporate the
gas in the discs in their proximity \citep[e.g.][]{trap98,sci24}.

The OmegaCAM data are affected by strong saturation within the central
$\approx5$ arcmin (0.56 pc at 387 pc) from $\theta^1$ Ori C in the Trapezium.
We decided to cover this gap in our data using the high resolution photometry
performed with the Wide Field and Planetary Camera 2 (WFPC2) on board the Hubble Space
Telescope (HST) for the Orion Treasury program~\citep{robberto13} published
by \citet{manara12} (hereafter WFPC2 sample). The authors used a combination of
broad and narrow-band (in particular F656N centred on the H$\alpha$ line)
filters to estimate EW(H$\alpha$), physical properties (including temperature
and luminosity) and mass accretion rates of the PMS stars in the ONC. Moreover,
we can use the catalogue published by \citet{dario09} who studied the physical
and accretion properties of stars in the ONC in a radius of 20 arcmin using the
Wide Field Imager (WFI) on the MPG/ESO 2.2m telescope in La Silla (WFI sample). The
combination of WFPC2, WFI and our data makes it possible to sample the central region
with high spatial resolution and to trace the accretor fraction within the ONC
from the centre up to 187 arcmin distance ($\approx22$ pc) from $\theta^1$ Ori C.

\subsection{Radial profile of the accretor fraction}
\label{sec:onc_radial}

\begin{figure}
\centering
\includegraphics[width=\hsize]{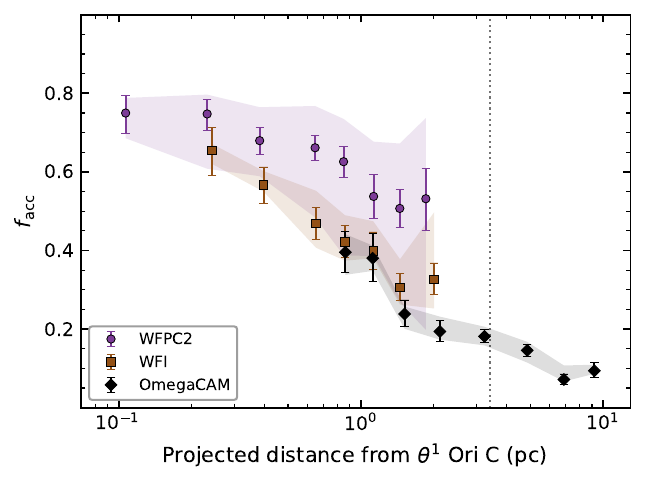}
\caption{Accretor fraction as a function of projected distance from
$\theta^1$ Ori C, measured independently in WFPC2, WFI and OmegaCAM (solid circles, squares and diamonds, respectively). Error bars are Wilson
intervals; shaded bands show the systematic effect of the equivalent-width
zero point ($\alpha=0.7$--$2.0$, Sect.~\ref{sec:onc}). Each survey retains
its own EW scale and selection response; the absolute fractions are not
cross-calibrated, and the profiles are not meant to be joined into a single continuous
radial sequence. Only their within-survey radial trends are compared.}
\label{fig:onc_radial}
\end{figure}
For both the WFPC2 and WFI samples we recomputed ages and masses against the same
PISA grid used in Sect.~\ref{sec:clock}, and we applied the White \& Basri
thresholds directly to each survey's own published equivalent widths. We show in
Fig.~\ref{fig:onc_radial} the comparison of the $f_{\rm acc}$ measured with the
WFPC2 ($f_{\rm acc}^{\rm WFPC2}$, purple circles), the WFI ($f_{\rm acc}^{\rm WFI}$, brown squares) and OmegaCAM (black diamonds) in
concentric annuli around $\theta^1$~Ori~C. We show with shaded bands the systematic effect of the unknown
equivalent-width zero point of each survey. In short, we multiplied each
survey's EW(H$\alpha$) by a rescaling factor $\alpha=0.7$--$2.0$ and we
then applied each time the White \& Basri selection. The band hence shows
how $f_{\rm acc}$ would change if a survey's EW scale were wrong by up to
a factor two.
Clearly, the accretor fraction
declines outwards in every survey: from $0.75$ to $0.53$ between 0.11 and 1.85
pc in WFPC2, from $0.65$ to $0.33$ between 0.24 and 2.0 pc in WFI, and from
$0.40$ to $0.09$ between 0.86 and 9.2 pc in OmegaCAM. Fitting
$\log(f_{\rm acc}) = a + b\log(r/{\rm pc})$ to each survey gives
slopes that agree with one another to within 2.7$\sigma$, while the
normalisations disagree by up to 7.0$\sigma$. A single slope common to the
three surveys is marginally disfavoured ($p=0.02$). We did not try to place the three
surveys on a common $f_{\rm acc}$ scale since their equivalent-width and
effective-temperature scales, and accretor definitions all differ.
What we report at this stage is not an agreement in the absolute level of $f_{\rm acc}$ within the adopted catalogues, nor a quantitatively common radial slope, but the fact that the decrease of $f_{\rm acc}$ with radius is recovered independently in all three.
We also found that the median stellar age within each individual radial
bin increases from 1.9 Myr inside 10 arcmin to 4.8 Myr at 40--80 arcmin and 5.7
Myr at 80--200 arcmin, in line with earlier work (\citealt{hild97};
\citealt{becc17}; \citealt{koun18}; \citealt{stra24}). As derived with the 25 sub-populations in Sect.~\ref{sec:clock}, $f_{\rm acc}$ of the local population within the ONC decreases radially while the median age of the stellar population increases. 

The same stratification is
imprinted on the kinematics: \citet{koun18} identify several kinematically
distinct populations in the ONC, and the \textit{Gaia} DR3 proper motions of our idcl = 1
members, once the systemic motion
$(\mu_{\alpha}^{*},\mu_\delta)=(1.145,0.203)$ mas yr$^{-1}$ is subtracted and the
perspective expansion is corrected using the APOGEE-DR17 systemic radial
velocity of 27 km s$^{-1}$ \citep{apogee17}, show an envelope that expands at
$+1.06\pm0.06$ km s$^{-1}$ at $\sim100$ arcmin while the inner $\sim30$ arcmin
are consistent with zero. According to the expansion velocity of each annulus and its isochronal age we report that the outermost members moved from $5.1\pm0.4$ to 11.3 pc, meaning that the stars likely were born in
a more compact configuration than we can see today but in a similar radial order. We hence interpreted the gradient as due to a genuine spatial gradient in the star formation history of the ONC.

\subsection{Accretion, age and gas in two dimensions}
\label{sec:onc_maps}

Now that we have identified the radial distribution of $f_{\rm acc}$ we can investigate if
the radial distribution of $f_{\rm acc}^{\rm WFPC2}$ against the age agrees with the distribution predicted by the gas-depletion clock derived in Sect.~\ref{sec:clock}. We used WFPC2 for this central-field comparison because it provides the
spatial resolution and H$\alpha$ coverage needed close to the Trapezium.
Within 0.15 pc, WFI has an EW measurement for only about 60\% of members,
compared with 95--100\% for WFPC2; its central bin is therefore unsuitable
for the core test. WFI remains part of the independent radial comparison
above, but its own EW and temperature scales also prevent treating it as
a calibrated extension of the WFPC2 map.

\begin{figure*}
\centering
\includegraphics[width=\hsize]{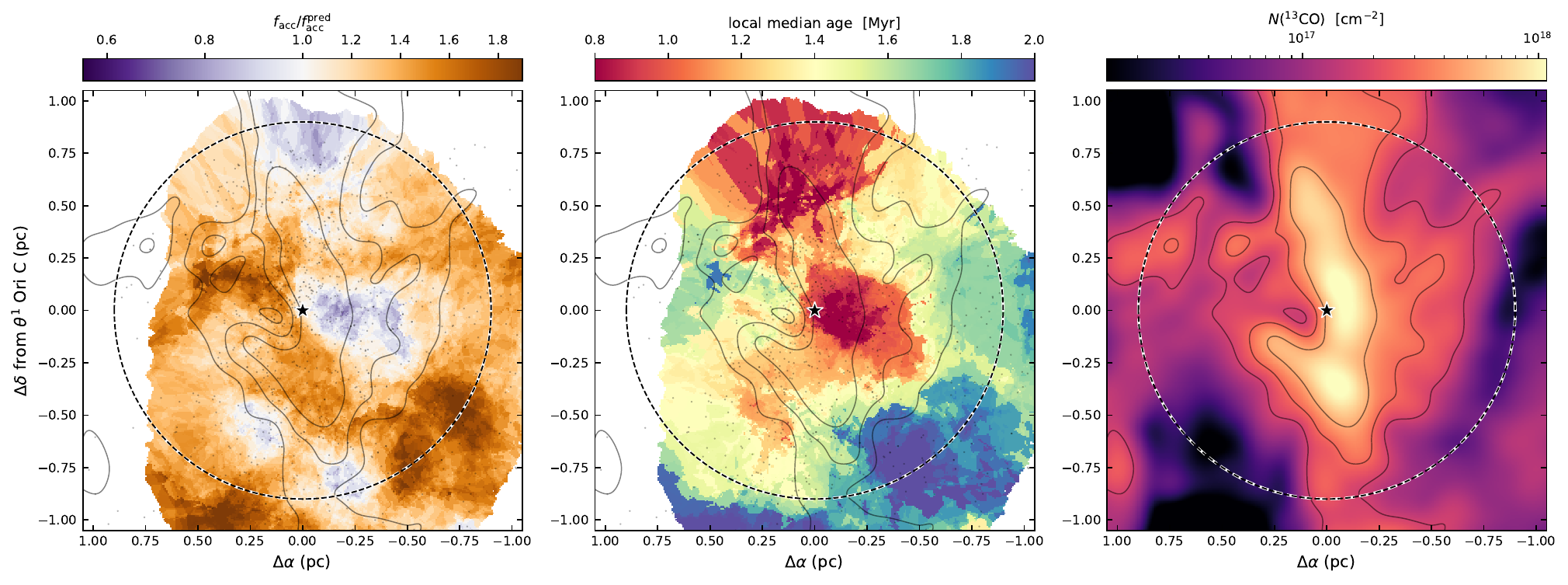}
\caption{Adaptive $k=35$ nearest-neighbour maps of the WFPC2 field.
Left panel: accretor fraction divided by the fraction predicted from the local
median age through Eq.~\ref{eq:facc} with $f_0=1$ and
$\tau_{\rm acc}=2.10$~Myr. Centre panel: local median age. Right panel: $N(^{13}$CO$)$ column density map from
\citet{kong18}, smoothed to 0.05 pc. Contours of the column density are
repeated on all three panels, the dashed circle marks the 0.90 pc radius within
which WFPC2 covers the full azimuth, and black dots are the individual members.
Neighbouring cells share stars and are therefore correlated.}
\label{fig:age_gas}
\end{figure*}

We show in the left panel of Fig.~\ref{fig:age_gas} a 2D map centred on $\theta^1$~Ori~C of the ratio between $f_{\rm acc}^{\rm WFPC2}$ and the value predicted for the local
median age from the exponential fit of the 25 sub-populations studied
previously. The central panel shows a map of the local median age on the same 2D
coordinates. Finally, on the right-hand side we show the $^{13}$CO column
density of the CARMA-NRO Orion survey \citep{kong18}, smoothed to 0.05 pc over
the same area covered by the other maps.

We recall that, as shown in Fig.~\ref{fig:onc_radial}, the accretor fractions 
derived from the WFPC2 and OmegaCAM catalogues are not on a common scale. In the overlap region between 1.25 and 2.50 pc, $f_{\rm acc}^{\rm WFPC2}=0.52$ while we measure $f_{\rm acc}=0.22$ for OmegaCAM. Since the prediction is calibrated on the OmegaCAM sub-populations, the whole map is displaced upwards by that offset and has a median ratio of 1.24.
With this caveat in mind, the map on the left-hand side seems to suggest a low
$f_{\rm acc}^{\rm WFPC2}$ with respect to the prediction in the vicinity of
$\theta^1$ Ori C and towards the North. At the same time, the age map shows that  the
spatial locations of apparently low $f_{\rm acc}^{\rm WFPC2}$ are also characterised by a 
lower median age of the underlying stellar population. Numerically, the accretor fraction varies only between 0.61 and 0.73, while the median age varies between 1.11 and 1.68 Myr. Since the predicted fraction is
exponentially sensitive to the age, the structure visible in the left panel is
produced by the age field of the central panel and not by any statistically significant variation of $f_{\rm acc}^{\rm WFPC2}$.

Our study indicates that the depletion of gas in the
vicinity of $\theta^1$ Ori C traced through $f_{\rm acc}^{\rm WFPC2}$, seems not to be significantly affected by external
photoevaporative effects. Interestingly, the comparison of the age map with the $N(^{13}$CO$)$ one (black
contours over-plotted on all maps) indicates that the youngest stars are found where the $^{13}$CO column density is highest~\citep[the dense molecular gas of OMC-1; e.g.][]{bally87, socci24}. It is important to clarify that an excess of veiling on the observed colour of the stars sitting along the molecular gas would cause an older isochronal age~\citep{lara25}, while we verified that the stellar extinction is uncorrelated with the
molecular column. 
Neither effect can therefore produce the correlation, which we
interpret as a signature that the youngest stars are forming in the vicinity of the densest gas
regions.

\section{Discussion and conclusions}
\label{sec:summary}

We have used the homogeneous $r$, $i$ and H$\alpha$ multi-band photometry collected with OmegaCAM within the ADHOC survey combined with \textit{Gaia} DR3 astrometric parameters to study the fraction of stars showing ongoing mass accretion in the Orion A and B regions. Using the clustering algorithm \texttt{OPTICS} in a 5D space, both in the native
astrometric parameters and in their conversion into Galactic Cartesian
coordinates and tangential velocities, we isolated more than 6000 high-probability members of the Orion region within 25 kinematically coherent sub-populations.

Using the H$\alpha$ excess as signature of ongoing accretion from a protoplanetary disc we isolated hundreds of bona fide accreting PMS members in the region. We studied how the fraction of discs showing ongoing accretion within each sub-population ($f_{\rm acc}$) evolves as a function of each individual sub-population age ($t$). We found that $f_{\rm acc}(t)=f_0 \, e^{-t/\tau_{\rm acc}}$ solidly describes the decay of accreting discs, with $\tau_{\rm acc} = 2.10^{+0.13}_{-0.14}$ Myr. This decay timescale is in full agreement with the spectroscopic H$\alpha$ benchmark
of \citet{fedele10} ($\tau = 2.3$\,Myr) which we reproduced in this paper homogeneously within a single star-forming complex. We remark that our study focuses on the decay of the gaseous component of the disc using the well established H$\alpha$ excess as accretor indicator. Our
$\tau_{\rm acc}\approx2.10$~Myr is a factor of $\sim2$ shorter than the dust
timescale~\citep[$\sim5$\,Myr;][]{pfalzner22, pol26}, as expected if accretion ceases before inner-dust clearing. In fact,
F10 in their seminal work found $f_{\rm acc}<f_{\rm IRAC}$ at every age on a
common cluster set. In line with the F10 result, \citet{pol26} recently obtained
$\tau_{\rm dust}=5.8\pm0.3$~Myr from a homogeneous IR-excess analysis of 33
Sco-Cen clusters, while \citet{delf25} recovered an accretion decay timescale in
the same association consistent with F10. Our work on Orion provides a third
independent test of this scenario. An important remark is that, since the
OmegaCAM+\textit{Gaia} selection samples the K0--M7.5 range homogeneously at a single
distance of $\sim400$~pc (Table~\ref{tab:subpops}), the short
$\tau_{\rm acc}$ we recover cannot be attributed to the distance-driven
high-mass selection bias identified by \citet{pfalzner22} in heterogeneous
analyses. Instead, the offset of our $\tau_{\rm acc}$ from the dust timescale
$\tau_{\rm dust}$ quantifies robustly the delay between the end of gas accretion
and the dispersal of the inner dust disc.

We complemented our study with the high spatial resolution WFPC2 catalogue of \citet{manara12} to follow the accretor fraction at sub-pc distances from $\theta^1$ Ori C. We found that $f_{\rm acc}^{\rm WFPC2}$ is highest closest to the massive star and declines outwards, while the median age of the population rises from 1.9 to 5.7 Myr over the same range. Once the observed fraction of accretors is divided by the value predicted from the age of the parent population, we found no deviation of $f_{\rm acc}^{\rm WFPC2}$ close to $\theta^1$ Ori C with respect to the predicted gas depletion that we measured using the 25 sub-populations. This might not be entirely surprising. \citet[][]{eisner18} used 
the Atacama Large Millimeter/submillimeter Array (ALMA) to perform a survey of discs in the ONC.
They find that disc masses decrease towards $\theta^1$ Ori C, contrary to the trend reported for the $f_{\rm acc}$ in our work. The important distinction might be that the millimetre continuum
traces the outer regions of a disc, while H$\alpha$ used in this work traces the accretion
within its innermost regions. Since external photoevaporation is expected to
erode a disc from the outside in~\citep[][]{Adams_2004, winter22}, the two diagnostics might not act on the same timescale with the accretion from inner disc continuing while the outer
disc is already being depleted. Hence, our result
should be read as a constraint on the survival of the inner disc
rather than of the entire disc in all its components.  

A fascinating context is offered by the proplyd
lifetime problem which describes how, given the high mass-loss rates measured in proplyds within the ONC, discs should have been already dispersed \citep[e.g.][]{stoe99}. \citet{winter19} argue that the proplyd lifetime problem does not have a single solution, but that an important contributing factor is the presence of a population of stars in the ONC core that is younger than the cluster's mean age. They attribute this age distribution to dynamical evolution, with the stars initially forming in a subvirial state with respect to the gas potential, causing the older stars to migrate outward and the younger stars to migrate inward. Our results are somewhat consistent with this picture.  As shown in Sect.~\ref{sec:onc} our data suggest that the older population is moving outwards, from $5.1\pm0.4$ to 11.3 pc, and the comparison between the two-dimensional age distribution around $\theta^1$ Ori C and the $N(^{13}$CO$)$ column density shows that the youngest stars sit where the molecular gas is densest. We cannot establish whether those stars formed in situ on the dense gas or fell towards it, since the two produce the same configuration, but a spatially localised young population coincident with the remaining molecular material is what their scenario requires. In a forthcoming paper we will assess this more quantitatively by measuring the mass accretion rates $\dot{M}_{\rm acc}$ across the region and testing them for an environmental signature.

\begin{acknowledgements}
We thank the anonymous referee for useful comments and suggestions that helped to improve the paper. The work presented is based on observations collected at the European Southern Observatory under ESO programme 096.C-0730(A) and 098.C-0850(A). This publication makes use of data products from the Two Micron All Sky
Survey, which is a joint project of the University of Massachusetts and
the Infrared Processing and Analysis Center/California Institute of
Technology, funded by the National Aeronautics and Space Administration
and the National Science Foundation. We also acknowledge the use of
GaiaUnlimited. The GaiaUnlimited project is funded by the European
Union's Horizon 2020 research and innovation programme under grant
agreement No 101004110. This work has made use of data from the European
Space Agency (ESA) mission \textit{Gaia}
(\url{https://www.cosmos.esa.int/gaia}), processed by the \textit{Gaia} Data
Processing and Analysis Consortium (DPAC,
\url{https://www.cosmos.esa.int/web/gaia/dpac/consortium}). Funding for
the DPAC has been provided by national institutions, in particular the
institutions participating in the \textit{Gaia} Multilateral Agreement. We are
indebted to the CASU for reducing the ADHOC images and producing
catalogues. This research has also made use of the APASS database,
located at the AAVSO website. CFM is funded by the European Union (ERC, WANDA, 101039452). Views and opinions expressed are however those of the author(s) only and do not necessarily reflect those of the European Union or the European Research Council Executive Agency. Neither the European Union nor the granting authority can be held responsible for them.
\end{acknowledgements}

\bibliographystyle{aa}
\bibliography{ref}
\begin{appendix}
\twocolumn[{%
\section{Description of Table~\ref{tab:subpops}}
\label{app:table}
{\centering
\settabletype
\caption{Properties of the 25 \texttt{OPTICS} sub-populations of Orion~A and B, sorted by age.}
\label{tab:subpops}
\renewcommand{\arraystretch}{1.15}
\resizebox{\textwidth}{!}{%
\begin{tabular}{clcccccccccccc}
\hline\hline
ID & Name\tablefootmark{a} & $N$ & $t$ & $\sigma_t$ & $\alpha$ & $\delta$ & $\varpi$ & $d$ & $\mu_{\alpha}^{*}$ & $\mu_{\delta}$ & $M_{5\%}$ & $M_{95\%}$ & $f_{\rm acc}$ \\
 &  &  & (Myr) & (Myr) & (deg) & (deg) & (mas) & (pc) & (mas\,yr$^{-1}$) & (mas\,yr$^{-1}$) & ($M_{\odot}$) & ($M_{\odot}$) & \\
\hline
15 & NGC~2068\,(51\%) + NGC~2071\,(34\%) & 145 & $2.5^{+0.3}_{-0.3}$ & 1.4 & 86.587 & $+$0.111 & 2.437 & 410 & $-$0.704 & $-$0.777 & 0.09 & 0.82 & $0.343^{+0.041}_{-0.039}$ \\
6 & $\sigma$~Ori\,(37\%) + RV~Ori\,(34\%) + NGC~2024\,(18\%) & 226 & $4.3^{+0.5}_{-0.4}$ & 1.9 & 84.777 & $-$2.556 & 2.498 & 400 & $+$1.468 & $-$0.566 & 0.08 & 0.72 & $0.170^{+0.027}_{-0.024}$ \\
11 & L1641S\,(51\%) + L1647\,(30\%) & 436 & $4.5^{+0.3}_{-0.2}$ & 2.6 & 85.617 & $-$8.373 & 2.343 & 427 & $+$0.300 & $-$0.587 & 0.11 & 0.86 & $0.134^{+0.017}_{-0.016}$ \\
1 & ISF~(ONC)\,(37\%) + NGC~1977\,(23\%) & 2565 & $5.0^{+0.3}_{-0.0}$ & 2.8 & 83.815 & $-$5.567 & 2.586 & 387 & $+$1.145 & $+$0.203 & 0.09 & 0.81 & $0.174^{+0.008}_{-0.007}$ \\
13 & L1616B\,(57\%) & 91 & $5.0^{+0.6}_{-0.2}$ & 2.1 & 77.151 & $-$3.090 & 2.588 & 386 & $+$1.190 & $-$0.842 & 0.09 & 0.77 & $0.100^{+0.036}_{-0.027}$ \\
2 & OBP-near\,(51\%) + OBP-near\,ext.\,(27\%) & 448 & $5.0^{+0.3}_{-0.1}$ & 1.8 & 84.121 & $-$1.321 & 2.793 & 358 & $+$1.749 & $-$1.208 & 0.09 & 0.80 & $0.059^{+0.012}_{-0.010}$ \\
12 & L1634\,(86\%) & 118 & $5.2^{+0.4}_{-0.2}$ & 1.6 & 80.809 & $-$4.378 & 2.637 & 379 & $+$1.787 & $-$1.038 & 0.10 & 0.82 & $0.076^{+0.028}_{-0.021}$ \\
9 & OBP-center\,(97\%) & 37 & $6.2^{+2.4}_{-0.8}$ & 1.3 & 84.552 & $-$0.163 & 2.439 & 410 & $-$0.074 & $-$0.474 & 0.13 & 0.83 & $0.200^{+0.076}_{-0.059}$ \\
7 & OBP-d\,(50\%) + OBP-far\,(15\%) + OBP-b\,(13\%) & 403 & $6.5^{+0.3}_{-0.3}$ & 3.1 & 83.193 & $-$1.634 & 2.412 & 415 & $+$0.032 & $-$0.218 & 0.10 & 0.91 & $0.023^{+0.009}_{-0.006}$ \\
20 & L1622\,(82\%) & 60 & $6.7^{+1.0}_{-1.5}$ & 2.4 & 87.537 & $+$2.789 & 2.488 & 402 & $-$1.143 & $-$1.777 & 0.14 & 1.04 & $0.175^{+0.056}_{-0.045}$ \\
3 & $\eta$~Ori\,(90\%) & 168 & $7.0^{+0.4}_{-0.2}$ & 2.2 & 81.993 & $-$1.950 & 2.810 & 356 & $+$1.148 & $-$1.220 & 0.10 & 0.89 & $0.018^{+0.013}_{-0.008}$ \\
16 & OBP-West\,(74\%) & 90 & $7.9^{+0.6}_{-0.9}$ & 3.6 & 81.521 & $+$0.339 & 2.395 & 417 & $+$0.178 & $+$1.353 & 0.12 & 0.99 & $0.034^{+0.025}_{-0.015}$ \\
5 & Brice\~no-1A\,(98\%) & 109 & $8.0^{+0.5}_{-0.9}$ & 2.2 & 82.490 & $+$2.726 & 2.888 & 346 & $+$1.620 & $-$0.469 & 0.10 & 1.00 & $0.047^{+0.025}_{-0.017}$ \\
4 & Brice\~no-1B\,(91\%) & 352 & $8.5^{+0.5}_{-0.4}$ & 2.4 & 81.176 & $+$1.650 & 2.886 & 346 & $+$1.362 & $-$0.063 & 0.09 & 0.95 & $0.026^{+0.010}_{-0.007}$ \\
8 & OBP-b\,(69\%) + OBP-center\,(10\%) & 170 & $8.6^{+0.5}_{-0.3}$ & 4.2 & 84.092 & $-$0.572 & 2.585 & 387 & $-$1.087 & $-$0.650 & 0.10 & 0.88 & $0.018^{+0.014}_{-0.008}$ \\
10 & OBP-far\,(50\%) + OBP-d\,(20\%) & 179 & $9.5^{+0.5}_{-0.6}$ & 3.6 & 83.850 & $-$1.729 & 2.372 & 422 & $-$1.307 & $+$0.976 & 0.11 & 0.95 & $0.012^{+0.011}_{-0.006}$ \\
21 & Orion~A-East\,(60\%) & 75 & $9.8^{+1.0}_{-0.8}$ & 4.9 & 87.484 & $-$5.311 & 2.231 & 448 & $-$2.521 & $+$0.291 & 0.09 & 0.90 & $0.014^{+0.022}_{-0.009}$ \\
19 & Orion~Y\,(68\%) & 157 & $11.0^{+0.4}_{-1.0}$ & 5.5 & 87.718 & $-$7.397 & 3.322 & 301 & $+$0.101 & $-$0.583 & 0.08 & 0.83 & $0.026^{+0.016}_{-0.010}$ \\
18 & old-Rigel\,(79\%) & 57 & $12.0^{+1.4}_{-1.8}$ & 5.6 & 79.066 & $-$6.048 & 3.396 & 294 & $+$1.700 & $-$2.899 & 0.09 & 0.92 & $0.056^{+0.040}_{-0.024}$ \\
14 & ASCC~20\,(46\%) + Brice\~no-1B\,(27\%) + OBP-near\,ext.\,(13\%) & 235 & $12.0^{+0.8}_{-0.6}$ & 5.0 & 82.100 & $+$1.710 & 2.748 & 364 & $-$0.564 & $+$0.777 & 0.10 & 0.86 & $0.004^{+0.007}_{-0.003}$ \\
17 & SO-6\,(60\%) & 109 & $12.2^{+1.0}_{-0.8}$ & 6.8 & 86.665 & $+$0.518 & 2.651 & 377 & $-$2.714 & $+$1.044 & 0.09 & 0.90 & $0.010^{+0.016}_{-0.006}$ \\
24 & \ldots\tablefootmark{b} & 93 & $12.8^{+1.2}_{-2.2}$ & 13.5 & 86.287 & $-$1.089 & 2.234 & 448 & $+$1.663 & $-$4.035 & 0.12 & 0.89 & $0.022^{+0.022}_{-0.011}$ \\
25 & SO-5\,(12\%) & 155 & $24.2^{+3.8}_{-3.0}$ & 21.2 & 79.939 & $-$4.944 & 3.133 & 319 & $+$0.155 & $+$5.220 & 0.10 & 0.82 & $0.007^{+0.011}_{-0.004}$ \\
23 & SO-4\,(17\%) & 134 & $28.0^{+2.5}_{-1.0}$ & 17.4 & 83.086 & $-$1.557 & 3.111 & 321 & $-$2.915 & $-$4.289 & 0.12 & 0.76 & $0.000^{+0.008}_{-0.000}$ \\
22 & \ldots\tablefootmark{b} & 110 & $30.0^{+7.5}_{-1.5}$ & 24.3 & 77.590 & $+$0.588 & 3.346 & 299 & $-$0.721 & $-$5.242 & 0.08 & 0.71 & $0.019^{+0.019}_{-0.009}$ \\
\hline
\end{tabular}}
\tablefoot{$N$: number of members; $t$: age of the best-fitting Pisa isochrone; $\sigma_t$: dispersion of the individual stellar ages; $\alpha$, $\delta$, $\varpi$, $d=1000/\varpi$, $\mu_{\alpha}^{*}$ and $\mu_{\delta}$: medians over the members; $M_{5\%}$ and $M_{95\%}$: 5th and 95th percentiles of the stellar mass of the usable members; $f_{\rm acc}$: bona fide accretor fraction with its 68\% Wilson-score interval. The columns are described in Appendix~\ref{app:table}.
\tablefoottext{a}{\texttt{SigMA} clusters of \citet{rott26} that occupy the same volume, with the percentage of our members they account for.}
\tablefoottext{b}{No \texttt{SigMA} cluster within 15~pc.}
}
\par}
\vspace{5mm}
}]

Table~\ref{tab:subpops} lists the properties of the 25 \texttt{OPTICS}
sub-populations, sorted by age. The sub-population IDs are the \texttt{OPTICS}
extraction order and carry no physical meaning. The age $t$ is that of the
best-fitting Pisa isochrone of the sub-population CMD, with the 16th--84th
percentile interval of its bootstrap distribution, while $\sigma_t$, the
dispersion (normalised median absolute deviation) of the individual stellar
ages within the sub-population, is dominated by the per-star uncertainties and
is an upper limit to any real age spread.

The names are those of the \texttt{SigMA} clusters of \citet{rott26} that
occupy the same volume. Each member was assigned to the nearest \texttt{SigMA}
cluster centre within 15~pc in 3D Galactic Cartesian coordinates, and a cluster
is listed if it accounts for at least 10\% of the members; where a
sub-population contains more than one \texttt{SigMA} cluster, all are listed
with the percentage of our members they account for. Overall, 77\% of our
members were assigned, and the listing is unchanged for an assignment radius
of 20~pc.

The mass range is described by the 5th and 95th percentiles of the
per-star Pisa mass over the usable members (i.e. over exactly the stars that
enter $f_{\rm acc}$). We used percentiles rather than extrema because the
observed minimum is set by a single star, and in nine sub-populations it
reaches 0.05~$M_{\odot}$, the lower edge of the Pisa grid. All sub-populations therefore sample
the same mass interval. The median mass varies over 0.16--0.37~$M_{\odot}$ and
is larger in the younger sub-populations ($\rho=-0.68$ with $t$), which are
also the more extincted ones ($\rho=+0.48$ with the median $A_V$), because
extinction truncates their low-mass end.

\section{Extinction and the sampled mass range}
\label{sec:selection_check}
A common star-forming complex reduces distance-driven selection differences
but does not guarantee common mass completeness. Among the 25 populations,
the median mass of usable members correlates with median extinction
($\rho=0.48$, $p=0.015$), whereas the fifth mass percentile does not
($\rho=0.08$, $p=0.71$); the tenth percentile gives $\rho=0.36$, $p=0.074$.
These are descriptive tests of the detected sample, not completeness limits.
As a sensitivity check, we repeat the accretor-fraction fit defined in
Sect.~\ref{sec:clock} within $0.3$--$0.8\,M_\odot$, recomputing fractions and
the old-population contamination floor after each cut. Using individual PISA
masses gives $\tau=2.32$ Myr ($[2.15,2.52]$ Myr); adding $A_V\leq1$ gives
2.25 Myr ($[2.08,2.44]$ Myr). Using population-isochrone masses instead gives
2.06 Myr ($[1.92,2.22]$ Myr) and 2.02 Myr ($[1.88,2.18]$ Myr), respectively.
Each fit retains 22 populations with at least ten selected usable members.
The persistence of a short decay timescale argues against mass weighting
alone producing the trend. However, neither these restrictions nor the
observed mass percentiles measure stars missing from the optical/\textit{Gaia}
catalogue. Differential extinction and crowding remain selection caveats;
an injection--recovery or independently selected deeper sample would be
needed to quantify them.

\end{appendix}

\end{document}